\pdfoutput=1
\documentclass[twoside,11pt]{article}

\usepackage{amsmath}   %
\usepackage[preprint]{jmlr2e}

\hypersetup{hidelinks,hypertexnames=false}
\usepackage[T1]{fontenc}  %
\usepackage{upquote}  %
\usepackage{fvextra}  %
\usepackage{enumitem}  %

\usepackage{placeins}

\usepackage{longtable,booktabs,array}
\usepackage{calc}
\usepackage{etoolbox}
\makeatletter
\patchcmd\longtable{\par}{\if@noskipsec\mbox{}\fi\par}{}{}
\makeatother
\usepackage{footnote}
\makesavenoteenv{longtable}
\makeatletter
\newsavebox\pandoc@box
\newcommand*\pandocbounded[1]{%
  \sbox\pandoc@box{#1}%
  \Gscale@div\@tempa{\textheight}{\dimexpr\ht\pandoc@box+\dp\pandoc@box\relax}%
  \Gscale@div\@tempb{\linewidth}{\wd\pandoc@box}%
  \ifdim\@tempb\p@<\@tempa\p@\let\@tempa\@tempb\fi%
  \ifdim\@tempa\p@<\p@\scalebox{\@tempa}{\usebox\pandoc@box}%
  \else\usebox{\pandoc@box}%
  \fi%
}
\def\fps@figure{tbp}
\makeatother
\providecommand{\tightlist}{\setlength{\itemsep}{0pt}\setlength{\parskip}{0pt}}

\usepackage{lineno}

\ShortHeadings{RAG over Compiled LLM-Wikis vs. Raw Documents}{Switzer and De la Cruz Weinstein}
\firstpageno{1}

\begin{document}

\title{RAG over Compiled LLM-Wikis vs. Raw Documents: Per-Stage Failure Attribution and Cost-Scaling}

\author{\name Callin M. Switzer \email scallin@amazon.com \\
        \addr Amazon
        \AND
        \name Juan Pablo De la Cruz Weinstein \email jcruam@amazon.com \\
        \addr Amazon}

\editor{}

\maketitle

\begin{abstract}%
An \emph{LLM-wiki} is a set of cross-referenced topic pages an LLM agent compiles from documents. We tested whether retrieving from an LLM-wiki improves answer quality and lowers query cost. We measured answer quality as claim recall, the fraction of reference facts present in an answer. We attributed each missing fact to its first failing stage among sources, compilation, retrieval, and answer generation. We built wikis from 150 to 600 EnterpriseRAG-Bench documents with Claude Sonnet 4.6 and Qwen3-32B. A file-browsing agent answered 100 single-hop questions from each wiki and its raw sources. Claim recall showed no systematic wiki advantage across corpus sizes. Only two of eight comparisons were significant, and they pointed in opposite directions. Claude Sonnet 4.6 had higher recall on raw sources at 600 documents and Qwen3-32B on the wiki at 150. Qwen3-32B compilation loss grew as inputs exceeded our 16K-token input budget. On multi-hop questions, recall did not differ significantly between wiki and raw sources. Wiki retrieval used about half the query tokens of raw retrieval. However, the one-time cost of compiling the wiki grew superlinearly with corpus size. The attribution method extends to ordered pipelines where one agent treats another's output as ground truth.
\end{abstract}
\vspace{1em}
  \begin{keywords}
    large language models, retrieval-augmented generation, RAG evaluation,
    LLM knowledge compilation, failure attribution
  \end{keywords}

\begin{center}\rule{0.5\linewidth}{0.5pt}\end{center}

\section{Introduction} \label{introduction}

Retrieval-augmented generation (RAG) is a method that lets a language model answer questions using information it was not trained on. RAG answers a query by retrieving passages relevant to the query from a document corpus and conditioning the language model's answer on them \citep{lewis2020rag}. In its naive form, the corpus is the raw documents. 

An LLM-wiki is a set of cross-referenced pages that an AI agent has compiled from a raw document corpus. The agent reads the corpus one document at a time. For each document, it searches the pages built so far, then creates new pages or updates existing ones. Information about the same topic from different documents is merged onto a shared page, so the LLM-wiki reorganizes and deduplicates the corpus by topic. 

The LLM-wiki has been proposed as a way to keep agents from having to re-discover related information from scratch \citep{karpathy2026llmwiki}. At query time, an AI agent can read this compiled LLM-wiki instead of the raw documents.

However, the process of creating an LLM-wiki may share common failure modes with other agentic output. For example, long-context models answer less accurately when the relevant material is in the middle of a long input (the ``lost in the middle'' effect, \citealp{liu2023lost}). Long-context benchmarks report falling accuracy as inputs lengthen \citep{hsieh2024ruler, bai2024longbench, zhang2024infinitebench}. The AI agent re-reads parts of the accumulated LLM-wiki at each step, so its context grows with the LLM-wiki size. Thus, we hypothesize that the agent compiling the LLM-wiki may increasingly lose facts as the LLM-wiki grows.

Several systems today preprocess a corpus into a structured artifact that retrieval then reads. GraphRAG extracts an entity graph and community summaries for query-focused summarization \citep{edge2024graphrag}. RAPTOR builds a recursive summary tree \citep{sarthi2024raptor}. HippoRAG adds a graph-structured long-term memory \citep{gutierrez2024hipporag}. LightRAG couples graph indexing with dual-level retrieval \citep{guo2024lightrag}. WiCER compiles an LLM-wiki and serves it whole in a key-value (KV) cache \citep{huerta2026wicer}. Closest in spirit, \citet{mombaerts2024metaknowledge} also run an LLM over every document before any query, generating synthetic question--answer pairs. They also summarize groups of questions that share metadata. At retrieval time, they use the relevant summary to rewrite the query, match the rewritten query against the synthetic questions instead of raw chunks, and return the corresponding answers. Their question--answer pass is per document, whereas the LLM-wiki agent rewrites existing pages as it reads, which is where both its hypothesized benefits and its compilation cost come from.  The current paper contributes the following:
\nopagebreak[4]
\vspace{-\parskip}
\begin{enumerate}
\tightlist
\def\labelenumi{\arabic{enumi}.}
\item
  \textbf{Sequential-failure attribution}. We develop a method that tracks where information gets lost in the LLM-wiki compilation and agentic retrieval process. A fact is ``lost'' when a claim from a reference answer is not preserved through to the generated answer. We attribute each lost fact to the first stage that failed to support it. The four stages are the raw sources, LLM-wiki compilation, retrieval, and answer generation. This attribution model can generalize to other multi-step agentic workflows where the output of one agent becomes the input for another agent.
\item
  \textbf{A comparison of retrieval from LLM-wiki vs. raw sources}. We compare claim recall (the fraction of a question's reference facts present in the generated answer) for agentic answers from a compiled LLM-wiki vs raw sources. We first evaluated performance over two LLMs and 4 corpus sizes. Second, we evaluated performance specifically on questions that required multiple documents to fully answer. 
\item
  \textbf{LLM-wiki compilation scaling}. We measure how LLM-wiki compilation cost scales with corpus size.
\item
  \textbf{Query-time cost.} We measure the token cost of answering from the compiled LLM-wiki versus agentic retrieval over the raw sources, for both single-hop and multi-hop questions.
  
\end{enumerate}

\begin{center}\rule{0.5\linewidth}{0.5pt}\end{center}

\section{Methods} \label{methods}

\begin{figure}[!b]
\centering
\includegraphics{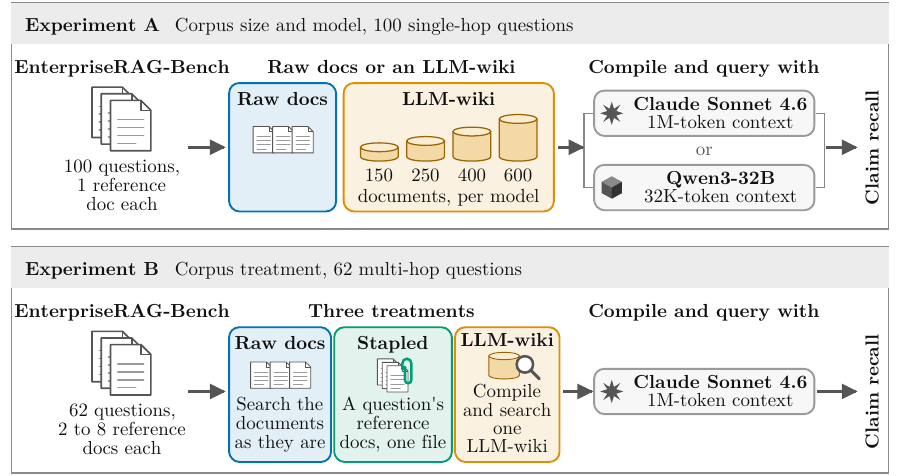}
\caption{Experimental design. Both experiments draw questions and reference documents from EnterpriseRAG-Bench and score answers by claim recall. Experiment~A (top) compiles LLM-wikis of four corpus sizes under two models, Claude Sonnet 4.6 and Qwen3-32B, and compares each LLM-wiki against the raw source documents on 100 single-hop questions. Experiment~B (bottom) holds the model fixed and compares three corpus treatments on 62 multi-hop questions: searching the raw documents as they are, stapling each question's reference documents into one file, and compiling one LLM-wiki.}
\label{fig:design}
\end{figure}

To measure LLM-wiki scaling and costs, we used the EnterpriseRAG-Bench \citep{sun2026enterpriseragbench} data set. We sampled question-answer pairs, and built 9 separate LLM-wikis (8 for Experiment A and 1 for Experiment B) using the source documents for the reference answers. We measured quality with \textbf{claim recall}, which we define as the fraction of a reference answer's facts that the generated answer supports. We conducted two separate experiments (Figure~\ref{fig:design}).

\emph{Experiment A:} First, we measured how LLM-wiki size and/or LLM model affected claim recall. We used single-hop questions (requiring only one reference doc per question). We created 4 different LLM-wikis of different sizes and repeated for 2 LLMs. We used Claude Sonnet 4.6 with a one-million-token context window and Qwen3-32B with an approximately 32K-token context window. We chose the two compilers at different ends of the design space and did not aim to rank models. One has a window that exceeds every corpus tested, and the other has a window that the corpora exceed.

\emph{Experiment B:} Second, we measured differences in claim recall for multi-hop questions. We identified 62 questions in the EnterpriseRAG-Bench data set where the question needed multiple raw source documents to answer the question completely. We used agentic search over three treatments: 1) raw source documents, 2) stapled source documents, where all the necessary documents needed were combined into a single document, and 3) LLM-wiki retrieval. Experiment B used only Claude Sonnet 4.6.

For both Experiment A and Experiment B, we use the same sequential failure attribution method (see Section~\ref{method-sequential-failure-attribution}), with Claude Sonnet 4.6 as the agentic judge. Figure~\ref{fig:pipeline} summarizes the attribution procedure.

\subsection{Benchmark Data Set}
We drew reference questions, answers, and their associated source documents from EnterpriseRAG-Bench \citep{sun2026enterpriseragbench}, an MIT-licensed benchmark (Appendix~\ref{app:benchmark-license}) built to reflect company-internal corpora. The benchmark provides a synthetic corpus of 511{,}962 documents across nine enterprise source types (largely Slack messages and Gmail threads, with Linear, Google Drive, HubSpot, Fireflies, GitHub, Jira, and Confluence making up the remainder). \citet{sun2026enterpriseragbench} generated the data set with cross-document coherence, where documents share projects, people, and initiatives. The data set also aims to include realistic noise such as misfiled documents, near-duplicates, and conflicting information. Its 500 questions span ten categories. Each question connects to a reference answer. All but the 30 questions in the \emph{high level} and \emph{info not found} categories also have labels identifying their source documents. We relied on the labels to select reference documents, to build each experiment's corpora, and to identify multi-hop questions. Note that the benchmark data set has an \texttt{answer\_facts} column. We used it to select the multi-hop questions for Experiment B (Section~\ref{experiment-b-methods-multi-hop-recall-and-query-cost}) and did not use it to grade answers (see Section~\ref{fact-decomposition}).

\subsection{LLM-Wiki Compilation} \label{llm-wiki-compilation}
The compiler follows the LLM-wiki design sketched by \citet{karpathy2026llmwiki}. The idea is that an agent reads the corpus one document at a time and maintains an LLM-wiki of topic-organized, cross-referenced markdown pages. AI agents later search and retrieve answers from this in place of the raw sources. We implemented the LLM-wiki compiler as a tool-use agent directly on the AWS Bedrock Converse API. One \emph{compilation step} ingested one source document as a fresh multi-turn process, beginning with a clean context that held only the fixed system prompt and that document. The agent worked through a tool-use loop of up to 20 turns, where each turn is one model call followed by the execution of the tools it requested. No conversational state crossed documents.

The LLM-wiki compiler agent had five tools available: 
\begin{enumerate}
\tightlist
    \item \texttt{read\_index}, which returns every LLM-wiki page title with its one-line summary.
    \item \texttt{search\_wiki}, a BM25 \citep{robertson2009bm25} search over full LLM-wiki content that returns matching pages, ranked by relevance score, each with its title and the first 200 characters of the page.
    \item \texttt{read\_page}, which returns one LLM-wiki page in full.
    \item \texttt{write\_page}, which creates a new page (writing its full body and index summary).
    \item \texttt{update\_page}, which revises an existing page. The LLM-wiki compiler, having read the page earlier in the step, supplies a complete new body that keeps retained content together with new facts. Note that the tool replaces the page entirely rather than patching it in place.
\end{enumerate}
Within a step, the system prompt directed the agent to first read the index, search for pages related to the source document, read the relevant ones, and then create or update pages, preserving every fact in the source and citing the source document id inline (see Appendix~\ref{app:compile-prompt} for the LLM-wiki compile prompt).

\subsection{Fact Decomposition} \label{fact-decomposition}
We decomposed each reference answer into atomic facts, following the decomposition step in FActScore \citep{min2023factscore}. An atomic fact is a single, self-contained, verifiable claim, phrased so it can be judged without the original question or answer. We used Claude Sonnet 4.6 on AWS Bedrock, temperature 0. Each answer was decomposed in a single AWS Bedrock \texttt{converse} call. The model was forced to call one tool, \texttt{record\_facts}, whose schema returns the facts as an array of strings. The fact list is therefore validated JSON returned by that one call. The output-token cap was 32{,}000, which was above the longest observed fact list.

Decomposition ran once per fixed reference-fact set, reused across every treatment graded against it. In Experiment A, decomposition happened twice, with similar numbers of facts (510 facts for Qwen3-32B-compiled LLM-wiki, 501 for Claude Sonnet 4.6-compiled wiki). In Experiment B we decomposed the reference answers once per treatment (raw, stapled, LLM-wiki). The full decomposition prompt is in Appendix~\ref{app:decomp-prompt}. 

To measure claim recall, we decomposed each reference answer into the individual claims it made. We did not use the benchmark's \texttt{answer\_facts} field for grading because an entry could combine several claims or specify something an answer must not say. Appendix~\ref{decomposition-failures-and-re-decomposition} describes how we identified failed decompositions in Experiment B, regenerated the affected fact lists, and reran grading for those facts.

\subsection{Agentic Retrieval} \label{agentic retrieval}
We answered each question with a Strands agent \citep{strands2025} that retrieves over a corpus. We used the same retriever, system prompt, and tool caps in all experiments. Every question was answered with an independent, empty context, so no state carried across questions. The agent had four read-only local file tools: 
\begin{enumerate}
\tightlist
    \item \texttt{files\_matching}, which returns the paths of files whose \emph{contents} match a regular expression (case-insensitive);
    \item \texttt{read\_file}, which returns a file's full contents;
    \item \texttt{list\_dir}, which lists the entries of a directory;
    \item \texttt{find\_files}, which returns the paths of files whose
\emph{name} matches a pattern.
\end{enumerate}
The agent searches candidate files with \texttt{files\_matching}, decides which to read and potentially repeats until it has assembled the answer (see Appendix~\ref{app:retrieval-prompt} for the agentic-retrieval prompt). This retrieval loop has the same structure as the compilation loop: each \emph{turn} is one model call followed by the execution of the tools it requested. Tool caps were 200{,}000 characters per \texttt{read\_file}, 2{,}000 entries per listing, and 2{,}000 files per \texttt{files\_matching} result, identical across treatments. These caps were set above the largest value any corpus could produce, so they did not bind. The full configuration is in Appendix~\ref{app:expb-design}.

For every question we logged the generated answer, the retrieved text pulled into context, the number of retrieval turns, tokens used, the count and paths of the distinct files read, and whether any tool call hit a cap.

\subsection{Sequential-Failure Attribution} \label{method-sequential-failure-attribution}

\begin{figure}[tbp]
\centering
\pandocbounded{\includegraphics[keepaspectratio]{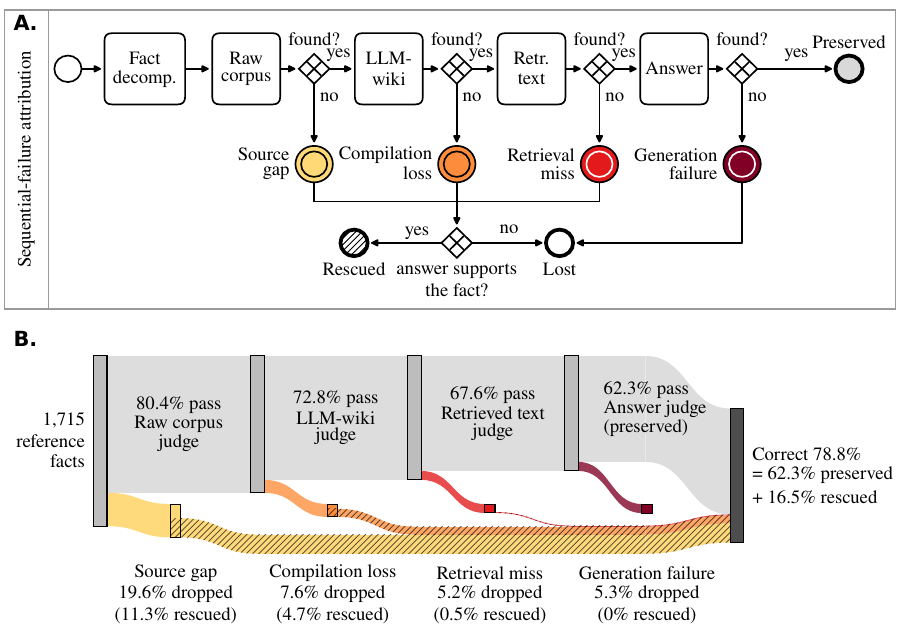}}
\caption{Sequential-failure attribution, shared by both experiments. (A) Each reference fact is checked against four pipeline artifacts in order (raw corpus, LLM-wiki, retrieved text, answer) and attributed to the first judge whose artifact does not support it. The rescue gate and the four loss stages are defined in Section~\ref{method-sequential-failure-attribution}. The question-answering pipeline that produces these artifacts is Figure~\ref{fig:design}. (B) Example Sankey diagram of where facts are lost end to end, drawn from the LLM-wiki treatment of Experiment B (1,715 reference facts; see Figure~\ref{fig:expb-waterfall} for the full per-treatment breakdown).}
\label{fig:pipeline}
\end{figure}

After we had decomposed reference answers into facts, and used an agent to answer questions, we needed to compare our agents' answers to the reference answers. We compared answers one atomic fact at a time. 

For each fact, we used Claude Sonnet 4.6 to categorize failure into sequential stages using an earliest-failure-wins rule (Figure~\ref{fig:pipeline}). We considered four possible places facts are lost:
\begin{enumerate}
\tightlist
\item
  \texttt{source gap}: the fact was judged to have never been written in the raw source.
\item
  \texttt{compilation loss}: the fact was in the raw sources but was not found in the compiled LLM-wiki.
\item
  \texttt{retrieval miss}: the fact was in the LLM-wiki but not in the pages retrieved at query time.
\item
  \texttt{generation failure}: the fact was retrieved but the answer omitted it.
\end{enumerate}

Facts that passed all stages were labeled ``preserved''. There were two checks for LLM-judge accuracy. First, no reference fact should be missing from the raw sources, so a fact labeled as a source gap is likely a judge or fact-decomposition error. Second, facts that were considered lost in an early stage but then recalled in the final answer are labeled as ``rescued'' because the agent still got the correct answer. The ``rescued'' label could have several causes, for example: inaccurate LLM-judge, agent inferred correct answer through related facts, agent knew the answer through the LLM's training knowledge, or the reference fact restated the question (Appendix~\ref{app:closed-book}). See Appendix~\ref{app:decomp-prompt} and Appendix~\ref{app:expb-design} for the decomposition and fact-attribution prompts.

We used Claude Sonnet 4.6 as an LLM-judge, a language model prompted to grade text \citep{zheng2023judging}. For each stage, the judge checked whether the fact was supported by a specific text. We used two judge types. A \emph{corpus-search judge} was given one fact and a corpus. It searched the corpus with the four file tools of the answering agent (Section~\ref{agentic retrieval}), then judged whether what it found supported the fact. The \texttt{source gap} stage ran this judge on the raw sources. The \texttt{compilation loss} stage ran it on the compiled LLM-wiki. A \emph{passage judge} was handed a fact along with a single passage. It judged whether the passage supported the fact. For failure attribution, \texttt{retrieval miss} used the passage judge on the text the answering agent retrieved, and \texttt{generation failure} used it on the generated answer. Both judge types ran at temperature 0 and returned a binary supported/not-supported verdict. In each, the agentic response ordered the reasoning before the supported boolean, so the judge wrote its analysis before committing to a decision. The prompts and full sampling parameters are in Appendix~\ref{app:expb-design}.

\subsection{Experiment A Detailed Methods: Scaling with Single-Hop Questions} \label{experiment-a-methods-scaling-on-single-hop-questions}

Experiment A probed how model and corpus size affect LLM-wiki compilation. We held variables constant except the LLM-wiki compiler model and corpus size. We measured claim recall and at which stage atomic facts were lost. 

We selected 100 questions from the benchmark's \emph{basic} category for Experiment A. These have a single reference document. Every treatment compiled the same 100 reference documents that were needed for the 100 reference answers. We used a factorial design, where we varied the LLM model used for retrieval and the corpus size. For LLM models, we used Qwen3-32B and Claude Sonnet 4.6. For corpus sizes, we chose 150, 250, 400, and 600 documents, with distractor documents as 50, 150, 300, and 500, respectively. Note that the last treatment had 601 realized documents due to duplicated document IDs, but we refer to it as the 600-document treatment throughout this paper. For each corpus size we kept the same order of the 100 reference documents, but injected varying numbers of distractors evenly throughout the compilation loop. The order of distractors was held constant. For example, the 600 doc run had 500 distractors, and the first 300 distractors were the same distractors as the 400-doc run. Every model used temperature 0. Within a model, the output-token ceiling was set to the model's own maximum (see Table~\ref{tab:model-config} for model information).

  \begin{table}[tbp]
  \centering
  \begin{tabular}{@{}lll@{}}
  \toprule
  Parameter & Claude Sonnet 4.6 & Qwen3-32B \\
  \midrule
  Bedrock model ID & \texttt{us.anthropic.claude-sonnet-4-6} & \texttt{qwen.qwen3-32b-v1:0} \\
  Context window & 1M tokens & 32{,}768 tokens \\
  Output-token ceiling & 128K tokens & 16{,}384 tokens \\
  Usable input per call & 872K tokens & 16{,}384 tokens \\
  \bottomrule
  \end{tabular}
  \caption{Model configurations for the LLM-wiki compilation experiments in Experiment A.}
  \label{tab:model-config}
  \end{table}

\subsection{Experiment B Detailed Methods: Multi-Hop Questions and Query Cost} \label{experiment-b-methods-multi-hop-recall-and-query-cost}

We asked whether an LLM-wiki improves an agentic retriever's answer quality or per-query cost on multi-hop questions, compared with retrieving over the raw source documents. We used only one retrieval agent (same model, tools, prompt, stopping behavior, and truncation caps) and varied only the corpus it searched. We created three corpora: raw, wiki, and stapled. The raw and wiki corpora were built the same way as in Experiment A. They contain no distractor documents. The stapled treatment co-located all necessary reference documents into a single document (see Appendix~\ref{app:expb-design}). The corpus came from 62 multi-hop questions, pulled from four EnterpriseRAG-Bench \citep{sun2026enterpriseragbench} categories. The counts and descriptions are in Appendix~\ref{app:expb-categories-sec}.

To select the multi-hop questions, we started with questions in EnterpriseRAG-Bench whose reference-document lists had at least two entries (N=93). Then we further reduced to 62 of those using an LLM-judge (Claude Sonnet 4.6). For each reference document, this judge decided which of the benchmark's \texttt{answer\_facts} the document alone supported. We excluded 17 questions as redundant because the best single document supported at least 90\% of the facts. We excluded 14 more because one document, or none, accounted for every fact that any reference document supported. One of these 14 listed the same document twice. For the 62 remaining questions, the number of documents needed to cover all supported facts was 2 for 29 questions, 3 for 18, 4 for 5, 5 for 4, 6 for 4, and 8 for 2.

\begin{table}[b]
\centering
\begin{tabular}{@{}lp{0.68\linewidth}@{}}
\toprule
Treatment & Corpus the agent searches \\
\midrule
raw & The original source documents \\
wiki & LLM-compiled markdown documents  \\
stapled & Each question's reference documents co-located into one file\\
\bottomrule
\end{tabular}
\caption{The three Experiment B (multi-hop) treatments. All three are searched by the same retriever and answerer.}
\label{tab:expb-treatments}

\end{table}

The corpus for all three treatments was the union of these questions' reference documents (239 distinct documents). We added no distractor documents to the corpora in Experiment B. The same Strands retriever agent used in Experiment A was also used in Experiment B, though note that Experiment B used only Claude Sonnet 4.6 as the LLM for all three treatments. Answer quality was measured as claim recall. We compared treatments on the overall values across all 62 questions.

\subsection{Cost Measurement} \label{cost-measurement}
We quantified cost at two places: tokens used when compiling the LLM-wiki vs querying a corpus to answer questions.

Compile-time cost is the cost of building the LLM-wiki. We defined cost as billed input tokens the compiler agent used. We measured tokens without prompt caching or other cost optimizations. Billed input tokens exceed the size of the LLM-wiki because each turn re-sends the whole conversation so far, so a tool result introduced on an early turn of a step is counted again on every later turn of the same step. We broke down each step's billed input to three parts. The first is the LLM-wiki index the agent re-reads at the start of every step. The second is the LLM-wiki content the agent pulls in through search and page reads. The third is the remainder, namely the source document, the prompt, and the agent's own prior turns (tool calls or any other text it wrote). 

Query-time cost is the cost of answering one question. We measured it as retrieval turns, tokens, and documents read. Experiment B token counts are input plus output tokens, summed over all model calls for a question.  We report query cost for Experiment B (multi-hop questions) in Section~\ref{experiment-b-results-multi-hop-recall-and-query-cost}. We report query cost for Experiment A (single-hop questions) in Appendix~\ref{app:query-cost}. The single-hop token counts for Experiment A are input tokens only. 

\subsection{Statistical Analysis} \label{statistics}
Per-question claim recall, the fraction of a question's reference facts present in the generated answer, was the primary quality metric. We also report the per-stage failure attribution. For Experiment A, we conducted statistical tests on paired differences in claim recall between the LLM-wiki and raw treatments at each corpus size. Each paired difference in claim recall used a two-sided Wilcoxon signed-rank test. We Holm-corrected p-values across the four corpus sizes within each model. As a check, we also corrected across all eight model-by-size comparisons. In Experiment B, all three treatments answered the same 62 questions. We used separate Friedman tests to compare treatments on per-question claim recall and total query tokens per question. We report Kendall's $W$ as the effect size for each test. For each outcome, we compared all three treatment pairs using two-sided Wilcoxon signed-rank tests and applied the Holm correction to those three $p$-values. We report pairwise results only when the corresponding Friedman test was significant.

\section{Results}

Across both experiments, the LLM-wiki showed no systematic claim-recall advantage. However, it used fewer query tokens on multi-hop questions. In four complete Claude Sonnet 4.6 runs, compilation cost grew superlinearly with corpus size.

\subsection{Experiment A Results (Scaling on Single-Hop Questions)} \label{experiment-a-results-scaling-on-single-hop-questions}

Across four corpus sizes and two compiler models, Experiment A measured per-question claim recall and compilation cost. We also tracked which reference facts passed every stage check and where the others first failed.

\subsubsection{Sequential Failure Attribution}
\begin{figure}
\centering
\pandocbounded{\includegraphics[keepaspectratio]{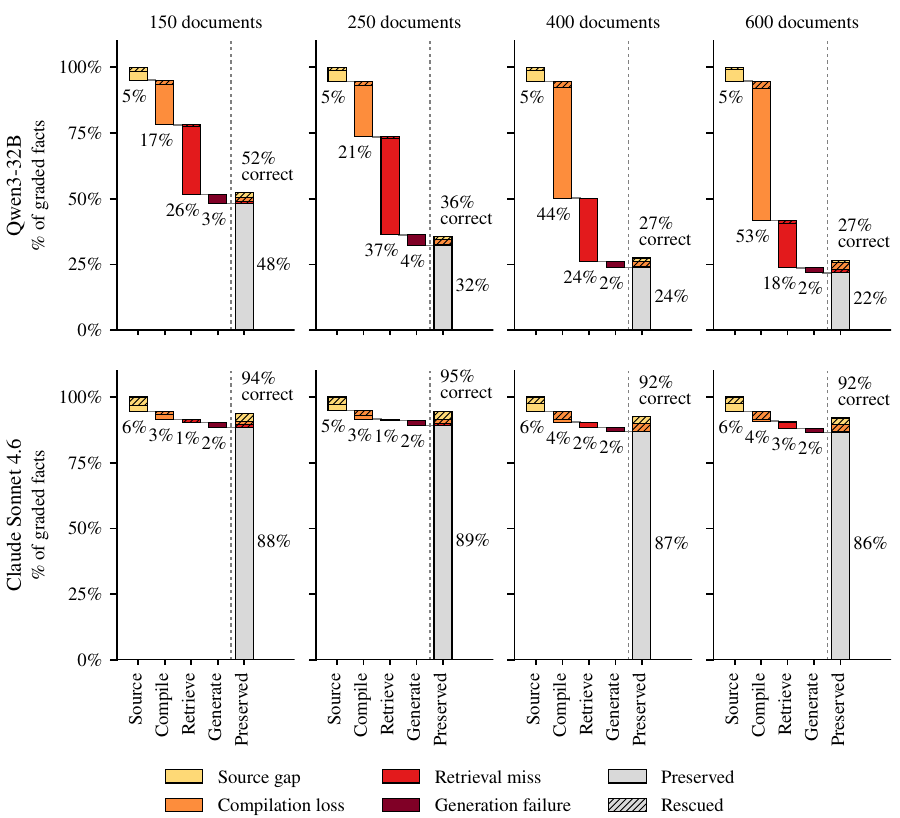}}
\caption{Sequential failure attribution, broken down by corpus size (150, 250, 400, 600 documents) and LLM-wiki compiler model. Each panel is one corpus size under one compiler model. Each panel partitions its facts exactly as the Sankey in Figure~\ref{fig:pipeline}B does, drawn here as falling bars so that all eight panels share one axis. Bars fall from 100\% by the percentage of facts each stage is the first to drop. The rightmost, gray bar in each panel is the percentage of facts preserved. Hatching marks rescued facts. A rescued fact is hatched twice, once inside the loss bar that dropped it and once in the cap above the gray bar, so a rescue can be traced to the stage it came from. Percentages were calculated by summing across all facts equally (regardless of question ID). Total facts are 510 facts for Qwen3-32B and 501 for Claude Sonnet 4.6.}\label{fig:waterfall}
\end{figure}

First, we quantified the stages at which atomic facts were lost during the LLM-wiki compilation and retrieval pipeline. Figure~\ref{fig:waterfall} presents the LLM-wiki pipeline's fact loss at each corpus size, under each compiler model. Qwen3-32B dropped a greater number of facts during the LLM-wiki compilation step than Claude Sonnet 4.6. In addition, the Qwen3-32B model dropped larger proportions of facts at the compilation stage as the corpus size grew. At 150 documents, Qwen3-32B dropped 17\% of facts, whereas at 600 documents, 53\% of facts were dropped (Figure~\ref{fig:waterfall}). Notably, we did not see a similar decline in the Claude Sonnet 4.6 run. 

Upon deeper investigation, we found Qwen3-32B had many context-window overflows, due to the 16K input tokens we allotted it from its 32K context window. In the 150-document run, the Qwen3-32B model first overflowed its context window during LLM-wiki compilation on the 76th compilation step. We further investigated the ``hard'' vs. ``soft'' compilation losses (Figure~\ref{fig:loss-split}). We define hard losses as context overflows that cause the LLM-wiki compiler model to entirely skip adding facts to the LLM-wiki. Soft losses, on the other hand, are facts that the LLM-wiki compiler model processed, but the retrieval model was never able to find in the LLM-wiki. We found that in the 150-doc run, only a few facts (2\%) were ``hard'' losses. However, by the 600-doc run 51\% of facts were ``hard'' losses. Furthermore, as the LLM-wiki grew, context window overflows became more and more common (Figure~\ref{fig:cost}).

The Claude Sonnet 4.6 model never had a context window overflow up to 600 documents. We estimated that it would start overflowing its context window by approximately 2{,}120 documents (Figure~\ref{fig:context-wall}). We also see no large degradation in percent of facts preserved in all corpus sizes tested. At 150 documents, the Claude Sonnet 4.6 compiler model preserved 88\% of facts, and at 600 documents it preserved 86\%. 

Note that Figure~\ref{fig:waterfall} shows approximately 5--6\% of facts as missing from the raw sources. According to the EnterpriseRAG-Bench data set, these facts should indeed be included in the raw sources. Thus, we interpret the 5\% as a measurement artifact of the combined fact-decomposition and attribution judges (see Appendix~\ref{app:decomp-prompt} and Appendix~\ref{app:expb-design} for the decomposition and fact-attribution prompts). A related artifact shows up in the ``rescued'' facts. We show between 3--6\% of facts were judged to have been dropped earlier in the pipeline, but then were judged to have been included in the final answer. This inconsistency likely reflects variance in the fact-attribution judge, though some portion may stem from the models' own parametric knowledge or from reference facts that restated the question (Appendix~\ref{app:closed-book}).

\subsubsection{Claim Recall for Raw Retrieval vs. LLM-Wiki Retrieval}
\begin{figure}
\centering
\pandocbounded{\includegraphics[keepaspectratio]{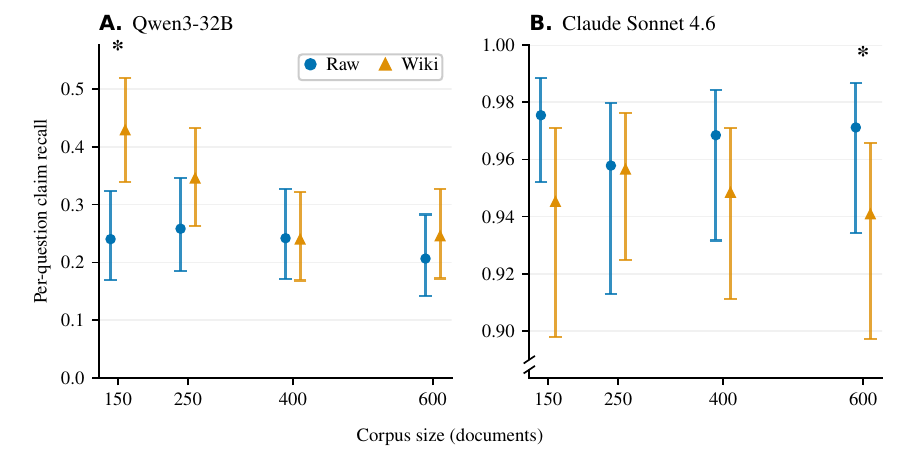}}
\caption{Per-question claim recall for Qwen3-32B and Claude Sonnet 4.6 among corpus sizes. Each panel represents an LLM-wiki compiler model. Blue circles mark claim recall for retrieval over the raw source documents, and orange triangles mark retrieval over the compiled LLM-wiki. Claim recall is weighted equally for each question, regardless of how many reference facts it has. This is question-weighted and not directly comparable to the fact-level proportions in Figure~\ref{fig:waterfall}. Error bars are 95\% bias-corrected and accelerated (BCa) bootstrap intervals over questions, 10,000 resamples. Note that Panel A (Qwen3-32B) uses a full 0-to-0.5 axis while Panel B (Claude Sonnet 4.6) uses a broken axis from 0.90 to 1.00 so that the small treatment differences are visible. Asterisks indicate statistical significance of paired differences (Table~\ref{tab:paired-diff}).}\label{fig:recall-size}
\end{figure}

We compared claim recall on the same 100 questions in both treatments. Figure~\ref{fig:recall-size} shows mean per-question claim recall for both models at all four corpus sizes. Only two of the eight comparisons were significant after Holm correction across the four sizes within each model. For Qwen3-32B at 150 documents, mean claim recall was 18.8 percentage points higher with the LLM-wiki than with raw sources (95\% CI: 9.7 to 28.2 points higher, adjusted $p = 0.002$). For Claude Sonnet 4.6 at 600 documents, mean claim recall was 3.0 percentage points lower with the LLM-wiki than with raw sources (95\% CI: 1.4 to 6.7 points lower, adjusted $p = 0.018$). Both differences remained significant when we applied Holm correction across all eight comparisons ($p = 0.003$ for Qwen3-32B and $p = 0.031$ for Claude Sonnet 4.6).

On some questions Qwen3-32B never returned an answer from the raw document corpus. Its prompt + context exceeded the 16K input tokens we allotted, so the request came back as an error. This happened on 9 questions at 150 documents, and on 9, 1, and 4 questions at 250, 400, and 600, respectively. It never happened over the LLM-wiki treatment for either model, and never with Claude Sonnet 4.6 on the raw corpus. We counted each of these as a retrieval miss, meaning the question stays in the comparison and none of its facts count as recalled. Appendix~\ref{app:overflow-sensitivity} shows a sensitivity analysis that supports the decision to keep these errors in the analysis as retrieval misses. 

To interpret the two differences that showed statistical significance, we examined how each answering agent used the corpus. Note that this analysis is post hoc and thus not statistically quantified. Both models searched the same raw corpora with the same tools and prompt, yet they behaved differently as retrievers (Appendix~\ref{app:docs-read}).

Under Qwen3-32B at 150 documents, per-question claim recall was significantly higher for retrieval over the compiled LLM-wiki than over the raw sources. We deep-dived the questions that drove the differences. 

First, we found that the Qwen3-32B retrieval agent did not open a single document on approximately 50\% of completed requests, at every corpus size and under both treatments. This was due to the retriever agent performing a search with the \texttt{files\_matching} tool, and returning zero results. Then the agent concluded that the information was not in the corpus. This proportion was similar on both the LLM-wiki corpus and the raw corpus (see Figure~\ref{fig:docs-read}), and thus does not explain why the LLM-wiki had higher recall than the raw corpus on the Qwen3-32B at 150 documents.

Second, we considered context window overflows in the Qwen3-32B retriever agent. In the 150-doc raw corpus, 9 questions ended in a context window overflow, but 0 questions overflowed on the 150-doc LLM-wiki corpus. Because these failures fall on the raw treatment only, they favor the LLM-wiki by construction. A sensitivity analysis showed the 150-document difference did not depend on how we scored them. Qwen3-32B's raw recall on those same 9 questions was zero at the other corpus sizes where the request completed, for eight of the nine failures (Appendix~\ref{app:overflow-sensitivity}).

Last, we examined which files Qwen3-32B opened in the 150-document runs. With raw sources, the agent opened at least one document on 50 questions and found the question's reference document on 27 of them (54\%). With the LLM-wiki, it opened at least one page on 55 questions and found a page that the judge identified as supporting a reference fact on 47 of them (85\%). Finding a relevant file more often may help explain the LLM-wiki's higher recall overall.

In contrast to the Qwen3-32B treatment, we found the opposite effect on the Claude Sonnet 4.6 treatment on the 600 document corpus. In this run, the raw retrieval exceeded LLM-wiki claim recall. Eighty-nine of 100 questions tied for claim recall in this experiment between the raw and LLM-wiki corpora. Of the remaining 11 questions, 10 favored raw, and one favored the LLM-wiki. When questions were broken down into atomic facts, we found 459 of 501 facts were recalled by both treatments, 26 by neither, 14 by raw only, and two by the LLM-wiki only. A case audit of these disagreements is available from the authors upon request (Section~\ref{data-and-code-availability}). With an LLM assistant, we traced all 16 discordant facts through the stage verdicts and grouped them by mechanism:
\begin{itemize}
\tightlist
    \item 3 compilation losses: the corpus-search judge found the fact in the raw sources but not in the compiled LLM-wiki. The LLM-wiki treatment therefore lost the fact before retrieval ran.
    \item 3 retrieval misses: the fact survived LLM-wiki compilation, but the retrieval agent opened an LLM-wiki page that did not carry it, so the passage judge found no support in the retrieved text.
    \item 1 generation failure: the LLM-wiki contained the fact and the retrieval agent opened the page that carried it, and then the answering agent left the fact out of its answer. 
    \item 5 judge inconsistencies: the raw answer and the LLM-wiki answer are semantically similar for the scored fact, though not lexically identical. The answer-grading judge (the passage judge applied to the generated answer) credited the fact for one treatment and not the other. In each of the five cases the judge's own rationale accepted the core content and then judged facts as not supported due to a modifier or a framing choice.
    \item 4 reference-fact specification cases: The wording of the decomposed reference fact left unclear what a final answer had to say to receive credit.
\end{itemize}

Post-hoc, we compared LLM-wiki vs. raw sources for lexical similarity to the reference answers. We measured lexical similarity to the reference answers using ROUGE-2 recall \citep{lin2004rouge}, without stemming. Among questions where the judge scored both treatments fully correct, mean ROUGE-2 recall was higher for raw answers than for LLM-wiki answers at every corpus size (Appendix~\ref{app:lexical-alignment}). Among questions where both treatments received full credit, mean answer length was 0.1\% to 5.7\% greater with the LLM-wiki than with raw sources across the four corpus sizes (Table~\ref{tab:lexical-alignment}). 

\subsubsection{Cost-Scaling for LLM-Wiki Compilation}
\begin{figure}
\centering
\pandocbounded{\includegraphics[keepaspectratio]{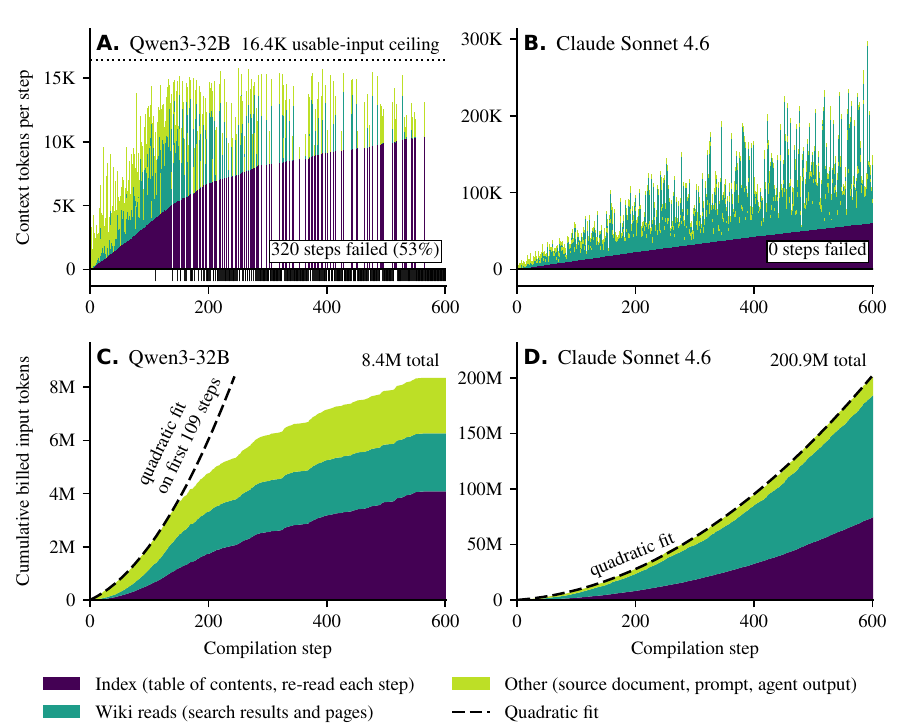}}
\caption{Compilation cost for the 600-document corpus under each LLM-wiki compiler model. (A, B) show input tokens per step, stacked by component. The horizontal line in A is the Qwen3-32B compiler's usable-input ceiling. The rug beneath marks the steps that failed due to context window overflow. The Claude Sonnet 4.6 compiler has no ceiling line drawn because its window was never approached. (C, D) show cumulative billed input, stacked by the same components, with a quadratic reference. The reference for the Qwen3-32B compiler is fitted only on the steps before failures begin. Each model column uses its own y-scale, so the panels are not directly comparable in magnitude across columns.}\label{fig:cost}
\end{figure}

We decomposed the cost of compiling an LLM-wiki into three categories: index, wiki reads, and other. Figure~\ref{fig:cost} decomposes both compilers' 600-document runs step by step. The compiler rereads the entire wiki index for each new document. If each document adds a fixed number of tokens to the index, doubling the number of documents roughly quadruples the total number of index tokens read.

Let $n$ be the number of source documents, processed one per step. Suppose each document adds $c>0$ tokens to the wiki index. Before processing document $k$, the compiler rereads the index entries from the previous $k-1$ documents. Counting one such read per step gives
\[
\sum_{k=1}^{n} c(k-1) = c\,\frac{n(n-1)}{2}.
\] 
Under this assumption, index reads alone give a quadratic lower bound ($\Omega(n^2)$) on total on the total number of input tokens sent to the model to build the wiki.

Across the four corpus sizes, total billed input tokens for the Claude Sonnet 4.6 compiler grew faster than linearly but more slowly than quadratically. Table~\ref{tab:cost-exponents} reports the fitted exponent of 1.67 (95\% CI [1.42, 1.92]). The fitted exponents were 1.93 for index reads, 1.70 for wiki reads, and 0.97 for other input tokens. Appendix~\ref{app:cost-fits} describes these fits and separately reports how tokens per step grew during the 600-document run.

With a fixed upper limit on input tokens per document, total billed input tokens grow linearly with the number of documents. To limit retrieval, the compiler could cap both the number of results and the total tokens returned by each index read or wiki search. See Appendix~\ref{app:formal-proof} for the assumptions and proof.

Table~\ref{tab:cost-exponents} reports the fitted power-law exponent for each component (index, LLM-wiki reads, and the remainder), with its percentage of the 600-document token total (for details on the power-law fits, see Appendix~\ref{app:cost-fits}).

\begin{table}[tbp]
  \centering
  \begin{tabular}{@{}llll@{}}
  \toprule
  component & exponent & 95\% CI & percentage of the 600-document token total \\
  \midrule
  index & 1.93 & [1.57, 2.30] & 37.1\% \\
  wiki reads & 1.70 & [1.58, 1.82] & 54.6\% \\
  other & 0.97 & [0.86, 1.08] & 8.3\% \\
  \textbf{total} & \textbf{1.67} & \textbf{[1.42, 1.92]} & 100\% \\
  \bottomrule
  \end{tabular}
  \caption{Power-law exponents in corpus size for the Claude Sonnet 4.6 compiler's billed input, fitted
  over the four corpus sizes (19.7M, 42.7M, 93.5M, and 200.9M billed input tokens at 150, 250, 400, and
  600 documents, with no failed steps at any size). An exponent greater than one means superlinear
  cumulative cost.}
  \label{tab:cost-exponents}
  \end{table}

Each compilation ran as one sequential process, because a step reads the LLM-wiki state the previous step wrote. Measured as that process's elapsed wall-clock time, the Claude Sonnet 4.6 runs took 4.6, 7.3, 11.8, and 17.1 hours at 150, 250, 400, and 600 documents, respectively. The four Qwen3-32B runs took 6.8 hours combined. The 239-document Experiment B compilation took 12.9 hours.

\begin{center}\rule{0.5\linewidth}{0.5pt}\end{center}

\FloatBarrier
\subsection{Experiment B Results (Multi-Hop Recall and Query Cost)} \label{experiment-b-results-multi-hop-recall-and-query-cost}
Experiment B evaluated claim recall and cost on 62 multi-hop questions from EnterpriseRAG-Bench \citep{sun2026enterpriseragbench}. Three treatments change the corpus the agent searched: the raw source documents, a stapled corpus that concatenates each question's cited documents into one file, and the compiled LLM-wiki.

\subsubsection{Claim Recall for Multi-Hop Questions}
\begin{figure}
\centering
\pandocbounded{\includegraphics[keepaspectratio]{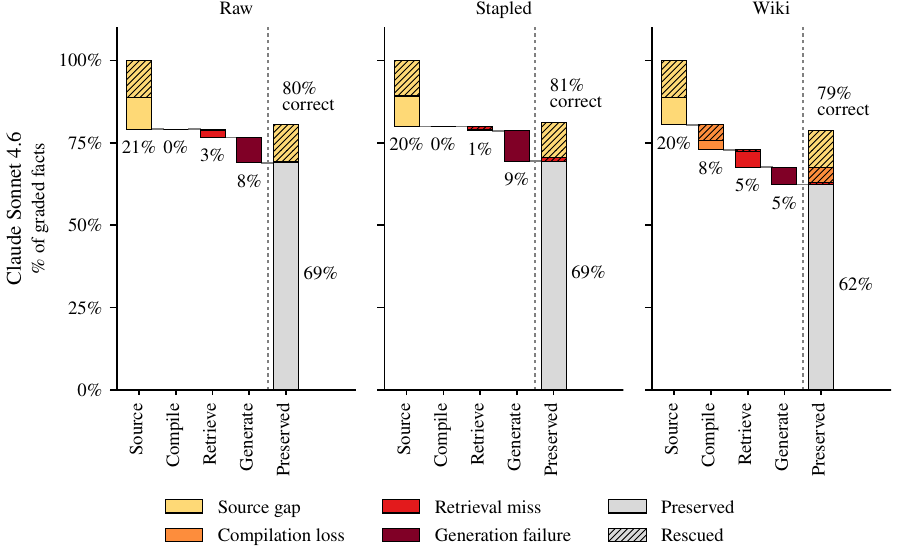}}
\caption{Sequential failure attribution on the 62 multi-hop questions, one panel per treatment. Same interpretation as Figure~\ref{fig:waterfall}. Raw and stapled have no compilation stage. Percentages are fact-level, as opposed to the question-level averages in Figure~\ref{fig:expb}. Table~\ref{tab:expb-first-stage} gives the exact fact-level counts.}\label{fig:expb-waterfall}
\end{figure}

Figure~\ref{fig:expb-waterfall} breaks down each treatment's reference facts by the first pipeline stage that failed to support them (similar to Experiment A). Compilation loss appears only under the LLM-wiki treatment (130 facts, 7.6\%), because only the LLM-wiki has a compilation stage. Notably, the Source gap percentage is near-constant across treatments. These are facts the corpus-search judge cannot locate in any source. Many of the facts that judge called absent still appear in the generated answer, so they are rescued. The preserved gap of 7 percentage points against raw (62\% against 69\%) narrows to 1.7 points once rescued facts are counted (78.8\% against 80.5\%). Table~\ref{tab:expb-first-stage} gives the exact counts.

Claim recall showed no statistically significant difference across the three treatments (Friedman test, \ensuremath{\chi^2_2} = 1.05, p = 0.59, Kendall's W = 0.008, n = 62). Mean claim recall was 0.827 for raw, 0.833 for stapled, and 0.798 for the LLM-wiki (Figure~\ref{fig:expb}A). Table~\ref{tab:expb-recall-cost} in Appendix~\ref{app:query-cost} gives those means alongside the token costs.

\FloatBarrier

\subsubsection{Retrieval Cost for Multi-Hop Questions}

\begin{figure}
\centering
\pandocbounded{\includegraphics[keepaspectratio]{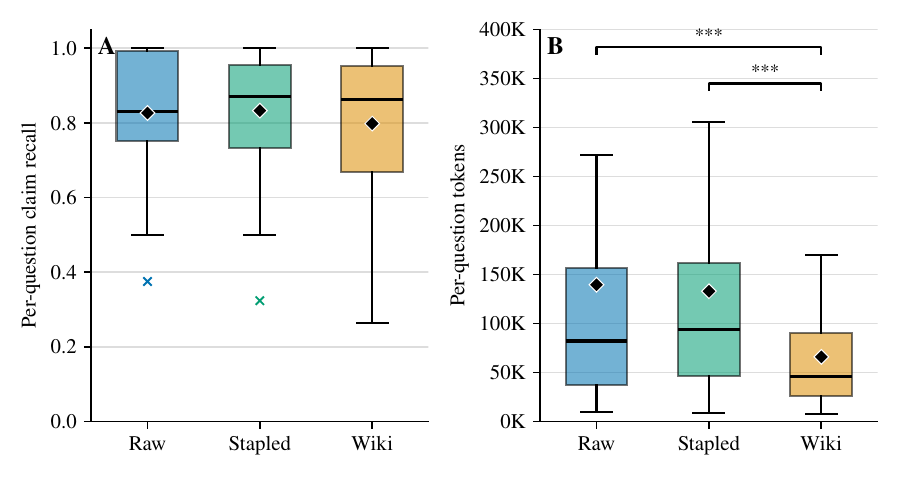}}
\caption{Per-question claim recall and query-time cost across the three treatments on 62 multi-hop questions. Questions are equally weighted (Figure~\ref{fig:expb-waterfall} reports the same runs as fact-level percentages). In each boxplot, the box spans the inter-quartile range, the line is the median, the filled diamond is the mean, and the whiskers extend to the most extreme value within 1.5 times the inter-quartile range of the box. The x markers are low-recall outliers. Panel (A) shows per-question claim recall. Panel (B) shows query-time tokens per question. The LLM-wiki treatment used about half as many query tokens as raw at the median (46K against 82K tokens) and at the mean (66K against 139K). The y-axis is capped at 400K and outliers are not shown: 8 raw, 3 stapled, and 3 LLM-wiki questions fall beyond the whiskers. Brackets mark significant pairwise differences (Wilcoxon signed-rank, Holm-corrected; p \textless{} 0.001).}\label{fig:expb}
\end{figure}

We found significant differences among treatments in query cost of multi-hop questions (Friedman \ensuremath{\chi^2_2} = 20.55, p \textless{} 0.001, Kendall's W = 0.17, Figure~\ref{fig:expb}B). The LLM-wiki answered each question for a mean of 65,945 tokens against 139,474 for raw, a paired saving of 73,529 tokens (Holm-adjusted Wilcoxon signed-rank p \textless{} 0.001). The LLM-wiki was also cheaper than stapled (mean 132,935 tokens; Holm-adjusted p \textless{} 0.001), while stapled and raw did not differ significantly (Holm-adjusted p = 0.67).  

The retrieval agent completed more turns on the raw corpus than on the LLM-wiki. It averaged 6.6 turns and 10.5 documents per question on raw, against the LLM-wiki's 4.3 turns and 6.1 pages; stapled averaged 4.4 turns and 5.3 files. Documents exceed turns because the agent issues several read calls in a single turn. 

The three corpora had different shapes, so file count and file size are candidate explanations for the cost difference (see Table~\ref{tab:expb-corpus-stats}). Of note, the LLM-wiki was the largest corpus, with 534 pages against raw's 239 documents and 2.2 times the total tokens. The stapled corpus had the fewest files (one per question), but had the largest number of tokens per file.

\section{Discussion} \label{discussion}

The findings did not support a systematic recall benefit, while LLM-wiki retrieval used fewer query tokens on the tested multi-hop questions.

\subsection{Does LLM-Wiki Answer Questions Better than Retrieval over Raw Documents?} \label{when-is-wiki-compilation-worth-its-cost}

Of all the experiments, we found only two cases where the LLM-wiki and raw source corpora differed significantly in claim recall. The first was under the Qwen3-32B model at 150 documents, and the second was under the Claude Sonnet 4.6 model at 600 documents. When we looked deeper into these differences, the post hoc analysis suggested that the LLM-wiki improved claim recall in the Qwen3-32B run with 150 documents because agentic retrieval found the correct document more often on the LLM-wiki vs. raw sources. The trend did not continue at larger corpus sizes, in part because at larger sizes the Qwen3-32B model could not compile an LLM-wiki effectively due to context window overflows. 

In contrast the Claude Sonnet 4.6 model had higher claim recall on the raw corpus vs. LLM-wiki in the 600 document corpus. When we looked at the different answers from the LLM-wiki vs raw sources under the Claude Sonnet 4.6 retriever, we found a variety of root causes. Some facts were dropped during LLM-wiki compilation (3), or not retrieved (3), or imprecisely generated from the retrieved info (1). A larger portion of the disagreements were due to judge inconsistencies (5) or fact decomposition ambiguity (4). We hypothesize that part of the difference is due to how the answers were worded. Answers generated from the raw sources were lexically closer to the benchmark's reference answers than answers generated from the LLM-wiki (Appendix~\ref{app:lexical-alignment}). We hypothesize that the judge tended to score lexically similar answers as better than paraphrased answers with the same semantic meaning. 

Prior to running the experiments, we had hypothesized that the LLM-wiki would tend to lose more facts as the wiki grew, due to the lost-in-the-middle effect \citep{liu2023lost}. We found no statistical evidence of this effect, though we cannot rule it out. The Claude Sonnet 4.6 model's compilation loss did not grow consistently with corpus size: 3.0\%, 3.2\%, 4.0\%, and 3.6\% of facts at 150, 250, 400, and 600 documents. However, the largest context window ever used was 298{,}000 of its 872{,}000 usable input tokens (34\%). The Qwen3-32B compiler used a higher percentage of its context window, but most failures were hard losses where the context window overflowed and an error was returned.

A related study, WiCER \citep{huerta2026wicer}, reports a crossover for full-context serving (the whole corpus loaded into the context window from a KV cache on every query, with no retrieval step). Full-context serving beats RAG on 30 curated articles (4.38 against 4.08 mean quality) but loses to RAG on 80 raw documents per topic (3.47 against 3.64). WiCER attributes the loss to attention dilution, where the model holds the answer in context and does not locate it.

We hypothesize that an LLM-wiki could answer questions about current values more accurately than raw retrieval when new documents revise earlier figures (though we did not test this). As an example, consider a financial institution that issues a report every week, where each report restates a figure that the newest report revises. If an agent ingests every weekly report into the raw corpus, a query for the current figure retrieves the value from every week, including stale ones, and must infer which is current. An LLM-wiki updated as each report arrives could instead revise the figure on its page, so the compiled page holds only the latest value and the query retrieves it without the stale ones. This advantage is specific to queries about the present. If the LLM-wiki keeps only the latest figure, a reader cannot use it to look up last week’s value. Benchmarks such as TempRAGEval test whether a system can retrieve evidence for the time period a question asks about \citep{zhang2024mrag}. Whether an LLM-wiki overwrites at all also depends on its compiler prompt. Ours did not instruct the compiler to supersede earlier facts.

\subsection{Does LLM-Wiki Improve Claim Recall on Multi-Hop Questions?} \label{wiki-multihop-discussion}
One proposed benefit of the LLM-wiki is that it groups related information into one file \citep{karpathy2026llmwiki}, making related information easier to find. Fewer searches mean fewer chances for retrieval to fail on multi-hop questions. 

Experiment B found no statistically significant difference in claim recall among the three treatments on multi-hop questions. On the 62 multi-hop questions, we found no evidence that co-locating related information either in the stapled corpus or the LLM-wiki corpus improved claim recall. We acknowledge, however, that with 62 questions, a small effect may escape detection.

\subsection{Does Retrieval over an LLM-Wiki Cost Less than over Raw Sources?} \label{wiki-cost-discussion}

Commercial compile-ahead systems argue that pre-compiling knowledge makes queries cheaper \citep{pinecone2026nexus}. In our study, on multi-hop questions, retrieval over the LLM-wiki used fewer query tokens on average than retrieval over raw sources (Figure~\ref{fig:expb}B). Evidence for input-token savings on single-hop questions was weaker (Table~\ref{tab:singlehop-cost}).

For multi-hop questions, the LLM-wiki answered the same questions at about half the raw corpus's token cost. The LLM-wiki was also cheaper than the stapled corpus. Though the stapled treatment had fewer files to search, the individual files were much longer than those of the raw and wiki treatments (Table~\ref{tab:expb-corpus-stats}). The LLM-wiki's short, single-topic pages let the agent read more precisely what the question needed. We note that the LLM-wiki corpus is larger than the raw corpus it was built from (534 pages against 239 documents, about 2.2 times the tokens). This growth does not mean the compiler failed to consolidate. About 43\% of the LLM-wiki's tokens are cross-reference links, per-page navigation, index summaries, and inline source citations rather than new prose, and the compiler does merge related documents, since about a third of pages draw on two or more source documents. The page count exceeds the document count because large topics are split into cross-linked sibling pages, not because each document became its own page. Appendix~\ref{app:corpus-expansion} decomposes the expansion.

The single-hop questions of Experiment A trend the same way. The LLM-wiki's mean query cost was lower than the raw corpus's at every corpus size, but only the 600-document comparison reached statistical significance (Holm-adjusted \emph{p} = 0.009; see Appendix~\ref{app:query-cost}).

Generally, the LLM-wiki showed lower token usage when retrieving an answer, compared to retrieving from the raw corpus. In total cost, however, the end user must also consider the price of compiling the LLM-wiki. For the LLM-wiki corpus to be cheaper overall, the per-question savings accumulated over time must offset the cost of building the LLM-wiki in the first place. This depends on query volume, number of hops required, document size, and corpus scale. A complicating factor is that the LLM-wiki gets increasingly expensive to build as it gets larger. In our runs, a four-fold size increase in the raw corpus raised compile cost ten-fold (19.7M to 200.9M billed tokens). This could be ameliorated in part by improving the scaling of the LLM-wiki compilation process (Appendix~\ref{app:formal-proof}), but may come with a trade-off of reduced quality of the LLM-wiki.

\subsection{How Does Sequential-Failure Attribution Generalize Beyond This Study?} \label{extensions}
Our method of sequential-failure attribution does not depend on the LLM-wiki concept. Given an ordered set of failure stages and a per-stage pass/fail signal for each reference fact, the rule assigns each fact to the first stage that fails it, or labels it preserved. The per-stage counts and the preserved count sum to the total number of facts. A fact assigned to a stage can still appear in the final answer, and we count those separately as rescued. In our setting, one LLM writes an artifact that another LLM uses as a source. Without verification, an error at one step can propagate to later steps \citep{cemri2025multiagent}. For example, a team might have an agent write the documentation for a codebase or the data dictionary for a database. When a person later asks a question about the documents, their agent answers from that AI-generated documentation as if it were authoritative. Without the original source, the answering agent cannot verify an omitted fact and may repeat an error in the documentation. Our sequential-failure attribution method is a way to measure where in such a chain the losses occur.

\section{Limitations} \label{limitations}

We acknowledge several limitations to the present study. First, EnterpriseRAG-Bench is synthetic \citep{sun2026enterpriseragbench}, so it may not reflect real enterprise documents or the questions people ask about them. Second, Experiment B tested multi-hop retrieval on 62 questions at one corpus size, with no added distractor documents. With 62 questions, we may have missed small differences in claim recall. We also do not know whether the LLM-wiki would still save query tokens in larger corpora or when the retriever must search through additional irrelevant documents. Third, claim recall, query cost, and retrieval misses depend on the retriever we held fixed across treatments (Section~\ref{agentic retrieval}). Retrieval over raw sources used no dense embeddings \citep{karpukhin2020dpr}, reranking \citep{nogueira2019reranking}, or query rewriting \citep{ma2023queryrewriting}. A stronger raw-source retriever could change the comparison. Fourth, we traced failures within a single LLM-wiki compilation strategy. We did not vary the compiler prompt or summarization procedure, so we cannot separate their effects from those of the compiler model. We also did not compare the LLM-wiki with GraphRAG \citep{edge2024graphrag}, RAPTOR \citep{sarthi2024raptor}, or per-document question--answer generation \citep{mombaerts2024metaknowledge}. Fifth, claim recall rewards coverage of reference facts without penalizing irrelevant detail. In the Sonnet runs, the median generated answer was about six times as long as the median reference answer. We did not test whether answers as short as the references would achieve the same recall. Last, we rely on an LLM both to grade answers and to search for evidence when attributing failures. In the Sonnet runs, Claude Sonnet 4.6 compiled the wiki, generated the answers, and graded them, so we cannot rule out a preference for its own outputs \citep{panickssery2024llm}. If the corpus-search judge overlooks a passage in the wiki, it may mark a fact as unsupported. We would then count that fact as a compilation loss even though the wiki retained it.

\section{Conclusion} \label{conclusion}

We measured how LLM knowledge compilation scales with corpus size, using sequential-failure attribution to localize where reference facts are lost. We found no systematic increase in claim recall when answers were retrieved from the LLM-wiki vs. raw sources. We did find query-time cost to be lower for the LLM-wiki. The cost of compiling the LLM-wiki grows superlinearly with corpus size, but we propose this can be reduced to linear cost if total tokens are bounded per step. In the full-index design we tested, the number of documents that can be compiled is limited by the compiler LLM's context window. On multi-hop questions the LLM-wiki showed no statistical difference in claim recall, but had about half the query cost.

\section{Data and Code Availability} \label{data-and-code-availability}

The compilation, retrieval, and attribution pipelines, the frozen run configurations, the logged step data, and the judge verdicts behind every reported number are available from the authors upon request, subject to institutional release approval. The case audit of the 16 discordant facts at 600 documents is also available upon request. It reproduces each question, the decomposed reference facts, both treatments' complete generated answers, and the judge verdicts. The step data, judge verdicts, and case audit contain text generated by Claude Sonnet 4.6 and Qwen3-32B. We provide these materials only so that readers can verify and reproduce the reported results.

\section{Use of Generative AI} \label{use-of-generative-ai}

The authors designed the study and outlined the paper. At the authors' direction, LLM-based assistants using several models through Amazon Bedrock wrote the code for the experiments and analyses. The authors reviewed the code and requested changes before it was run. The assistants drafted text from the outline, and the authors revised those drafts. At the authors' request, the assistants also checked the numbers reported in the paper against the run artifacts and traced the 16 discordant facts in the 600-document Sonnet comparison through the stage verdicts. The authors reviewed those findings. Details of the assistant models are available from the authors upon request. The authors take full responsibility for the paper's content.

\acks{We thank Jianhong Xin, Laurent Mombaerts, Ria Narayanan, Jonathan Taws, and Himanshu Kulkarni for reading the manuscript and helping us revise and improve the figures and the text. This work was conducted at Amazon, which employed both authors and provided the compute used in all experiments. The authors declare no other competing interests.}

\appendix

\section{Bounding the Token Cost of Building an LLM-Wiki} \label{app:formal-proof}
In our experiments, the compiler read the full wiki index for each source document. The index listed every page title and a short summary. As the wiki grew, the compiler had to read more text to decide where the next document belonged. If the index grows in proportion to the number of documents, doubling the document count roughly quadruples the tokens spent reading the index alone.

One way to limit compilation cost is to give the compiler a fixed budget of $L$ input tokens per source document. This budget would cover all model calls used to process that document, counting repeated text each time it is sent. Processing $n$ documents would then use at most $nL$ input tokens. To stay within the budget, the compiler could read selected index entries and passages from relevant pages rather than the full index or whole pages.

While a fixed input budget would limit compilation cost, it could also make related facts harder to find. If the compiler misses an existing page on a topic, it might create a second page rather than update the first. An agent answering a later question might then read one page and miss relevant facts on the other. We did not test this design, so its effect on answer quality remains unknown.

\section{Cost-Fit Details}\label{app:cost-fits}

To estimate how compilation cost scaled with corpus size, we summed billed input tokens over each Claude Sonnet 4.6 run. We fit log token count against log corpus size, separately for the overall total and for each cost component. Each fit used only four data points, one per corpus size (150, 250, 400, and 600 documents). The fitted slopes are the power-law exponents in Table~\ref{tab:cost-exponents}.

To estimate how retrieval changed during compilation, we used all 601 steps of Claude Sonnet 4.6's 600-document run. We fit the number of tokens returned at each step against step number, separately for index reads and wiki reads. Wiki reads include both search results and page reads. The fitted increase per compilation step was about 100 tokens for index reads and 126 tokens for wiki reads.

In both analyses, we fit the lines by least squares with an intercept and calculated 95\% confidence intervals for the slopes using Student's $t$ distribution.

\section{Query-Time Cost} \label{app:query-cost}

Query cost is the number of tokens the retrieval agent spends answering one question, measured from the retrieval phase with the same four-tool agentic retriever used throughout (\texttt{list\_dir}, \texttt{read\_file}, \texttt{find\_files}, \texttt{files\_matching}). The multi-hop query-cost result appears in the main text as Figure~\ref{fig:expb}; Table~\ref{tab:expb-recall-cost} below gives its exact per-treatment values. This appendix also reports the single-hop counterpart.

\subsection{Multi-Hop Recall and Query Cost}
\label{multi-hop-recall-and-query-cost}

On the 62 multi-hop questions, mean claim recall ranged from 0.798 to 0.833 across the three treatments. The LLM-wiki used the fewest tokens per query by both mean and median (Table~\ref{tab:expb-recall-cost}).

\begin{table}[b]
\centering
\begin{tabular}{@{}lrrr@{}}
  \toprule
  Treatment & Mean claim recall & Mean tokens/query & Median tokens/query \\
  \midrule
  raw     & 0.827 & 139,474 & 81,996 \\
  stapled & 0.833 & 132,935 & 93,758 \\
  wiki    & 0.798 &  65,945 & 46,148 \\
  \bottomrule
\end{tabular}
\caption{Claim recall and query cost by treatment (62 multi-hop questions,
  Claude Sonnet 4.6 answerer). Claim recall is averaged per question to get
  the overall mean. It differs from ``preserved'' in
  Table~\ref{tab:expb-first-stage} because it also includes rescued facts
  that showed up in the final answer but were considered as lost by an
  earlier judge.}
\label{tab:expb-recall-cost}
\end{table}

\subsection{Single-Hop Query Cost} \label{single-hop-query-cost}

\begin{figure}
\centering
\pandocbounded{\includegraphics[keepaspectratio]{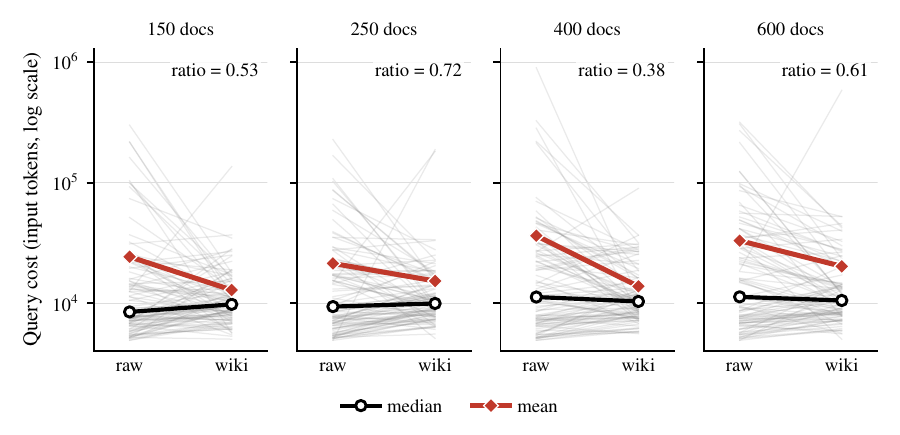}}
\caption{Single-hop query cost for Claude Sonnet 4.6 (100 questions per corpus size). Each faint line connects the input tokens used for one question with raw documents (left) and the compiled LLM-wiki (right) on a log scale. Red lines connect the treatment means and black lines connect the medians. Each panel gives the ratio of mean LLM-wiki cost to mean raw cost. The LLM-wiki used fewer tokens on average at all four sizes.}\label{fig:singlehop-cost}
\end{figure}

On the 100 single-hop questions of Experiment A, Claude Sonnet 4.6 used fewer input tokens per query on average with the LLM-wiki than with raw documents at all four corpus sizes (Table~\ref{tab:singlehop-cost}, Figure~\ref{fig:singlehop-cost}). Only the 600-document comparison reached significance in a two-sided Wilcoxon signed-rank test of the paired differences (unadjusted $p = 0.002$, Holm-adjusted $p = 0.009$ across the four sizes).

Single-hop query costs were right-skewed for raw documents: the mean was 2.3 to 3.2 times the median. Despite the lower means for the LLM-wiki, the median paired difference was under 1,000 input tokens in magnitude at every size. The LLM-wiki used a median of 685, 938, and 363 more input tokens per question at 150, 250, and 400 documents, respectively, and 612 fewer at 600 documents.

\begin{table}[t]
\centering
\small
\setlength{\tabcolsep}{6pt}
\begin{tabular}{rrrrrr}
\toprule
Corpus size & Raw mean & Raw median & LLM-wiki mean & LLM-wiki median & Wilcoxon \emph{p} \\
\midrule
150 & 24{,}251 &  8{,}458 & 12{,}863 &  9{,}774 & 1.000 \\
250 & 21{,}365 &  9{,}364 & 15{,}278 &  9{,}944 & 1.000 \\
400 & 36{,}306 & 11{,}240 & 13{,}788 & 10{,}334 & 0.169 \\
600 & 33{,}018 & 11{,}280 & 20{,}219 & 10{,}527 & \textbf{0.009} \\
\bottomrule
\end{tabular}
\caption{Single-hop per-query input tokens by corpus size (100 questions,
Claude Sonnet 4.6 answerer, four-tool agentic retriever). Means and medians are taken over the
100 per-question input-token counts in each treatment. The \emph{p} values are paired across
those questions and test the per-question differences, LLM-wiki minus raw, rather than the
difference between the two means. The Wilcoxon signed-rank test ranks those differences by size,
and is Holm-adjusted across the four corpus sizes. Bold marks the one significant comparison.}
\label{tab:singlehop-cost}

\end{table}

\subsection{Scope and Future Work} \label{scope-and-future-work}

The multi-hop cost result comes from the 62 multi-hop questions in EnterpriseRAG-Bench, where a multi-hop question is one whose reference answer needs more than one source document. The set is small, and the benchmark was not built to grade multi-hop retrieval. A purpose-built multi-hop benchmark with labeled supporting evidence would let us test whether the query-cost advantage holds across more questions and deeper hop counts. Candidates include MultiHop-RAG \citep{tang2024multihoprag}, with 2,255 queries that each need 2--4 pieces of evidence, and MuSiQue-Ans \citep{trivedi2022musique}, with 24,814 questions requiring 2--4 reasoning hops and labels identifying the supporting paragraphs.

A separate direction is the superseded-corpus setting raised in Section~\ref{when-is-wiki-compilation-worth-its-cost}, where documents are revised over time and queries ask for the current state. Testing whether in-place compilation serves the current value more accurately than retrieval over all versions would need a benchmark with dated, superseding document revisions and a metric that scores current-state accuracy.

\FloatBarrier

\section{Experiment B Design and Implementation Details}
  \label{app:expb-design}

  Table~\ref{tab:expb-first-stage} gives the reference-fact counts behind
  Figure~\ref{fig:expb-waterfall} for each treatment.

  \begin{table}[tbp]
    \centering
    \begin{tabular}{@{}lrrr@{}}
      \toprule
      First failing stage & raw & stapled & LLM-wiki \\
      \midrule
      Absent from sources & 363 (20.9\%) & 350 (20.0\%) & 336 (19.6\%) \\
      Lost in compilation & 0 (0\%) & 0 (0\%) & 130 (7.6\%) \\
      Not retrieved & 45 (2.6\%) & 24 (1.4\%) & 90 (5.2\%) \\
      Not generated & 134 (7.7\%) & 160 (9.2\%) & 91 (5.3\%) \\
      Preserved & 1,199 (68.9\%) & 1,213 (69.4\%) & 1,068 (62.3\%) \\
      \midrule
      Total facts & 1,741 (100\%) & 1,747 (100\%) & 1,715 (100\%) \\
      \midrule
      Rescued (derived) & 202 (11.6\%) & 207 (11.8\%) & 283 (16.5\%) \\
      Supported in final answer (derived)
        & 1,401 (80.5\%) & 1,420 (81.3\%) & 1,351 (78.8\%) \\
      \bottomrule
    \end{tabular}
    \caption{Reference facts by the first pipeline stage that failed to support
      them, per treatment, as count (percentage of that treatment's facts).
      These are the exact counts behind Figure~\ref{fig:expb-waterfall}.
      Each cell counts atomic facts decomposed from the 62 multi-hop reference
      answers; the reference answers were decomposed once per treatment, so
      column totals differ slightly and each treatment is its own denominator.
      A fact counts toward the earliest stage that failed it, so each fact
      appears exactly once and the first five rows sum to the treatment's total.
      Only the LLM-wiki treatment has a compilation stage, so compilation loss
      is structurally zero for raw and stapled.  The last two rows are derived and do not add to the total: a rescued fact
      is one an earlier stage judged lost that the final-answer judge then found
      supported, and the final row is preserved plus rescued.}
    \label{tab:expb-first-stage}
  \end{table}

\subsection{\texorpdfstring{Why Include the \texttt{stapled} Treatment}{Why Include the Stapled Treatment}} \label{why-include-the-stapled-treatment}

The raw and LLM-wiki treatments are the two deployable systems (Table~\ref{tab:expb-treatments}). On the other hand, the stapled treatment is a non-deployable reference that isolates the value of co-locating a question's cited documents without model synthesis. For each question, its cited documents are concatenated into one file. The stapled treatment is a reference point for the value of co-location without synthesis. Raw, by contrast, leaves the answer-bearing facts scattered, so the agent must assemble multiple files to fully answer. 

\subsection{Retrieval Tool Configuration} \label{retrieval-tool-configuration}

In both experiments, a Strands agent searched one corpus per question using four read-only tools: \texttt{files\_matching}, \texttt{read\_file}, \texttt{list\_dir}, and \texttt{find\_files}. The system prompt, stopping rule, and tool-output caps were the same in both experiments. The system prompt (Appendix~\ref{app:retrieval-prompt}) directed the agent to find candidate files with \texttt{files\_matching}, read promising files, and answer only from the retrieved text.

  In Experiment A, Qwen3-32B and Claude Sonnet 4.6 each answered questions
  over both raw documents and compiled LLM-wikis. In Experiment B, Claude
  Sonnet 4.6 answered questions in all three treatments: raw, stapled, and
  LLM-wiki.

The agent had no line-oriented \texttt{grep} tool. A \texttt{grep} tool caps on matching lines and can stop before listing a file whose matches fall past the cap, which hides whole files unevenly across corpora of different shape. \texttt{files\_matching} lists whole files, so no file is hidden in that way.

Tool caps were fixed at 200,000 characters per \texttt{read\_file}, 2,000 entries per listing, and 2,000 files per \texttt{files\_matching} result. The caps were identical across the treatments and set above the largest value any corpus could produce, so they did not bind in the reported runs. 

For each query we recorded:

\begin{itemize}
\tightlist
\item
  retrieval turns (agent loop cycles),
\item
  billed input, output, and total tokens,
\item
  the count and corpus-relative paths of the distinct files read,
\item
  any cap hits,
\item
  the generated answer,
\item
  the retrieved text.
\end{itemize}

Queries that stopped for any reason other than a normal end-of-turn, for example truncation or a tool error, were raised as errors rather than recorded as complete answers. The run's resolved parameters were frozen before execution: exact question ids, model, caps, tool set, and system prompt.

\subsection{Attribution Implementation Details} \label{attribution-implementation-details}

We decomposed each reference answer into atomic facts. For each fact, we recorded the first stage at which the judge did not find support: \texttt{source\_gap}, \texttt{compilation\_loss} (LLM-wiki only), \texttt{retrieval\_miss}, or \texttt{generation\_failure}. A fact was attributed to \texttt{generation\_failure} only if the judge found support at every earlier stage but not in the final answer. For claim recall, we counted every fact the judge found supported in the final answer, even if it had not found support at an earlier stage. The attribution judge searched a corpus root with the same class of local read-only tools and used Claude Sonnet 4.6 throughout.

\subsection{Attribution Judge Prompts and Parameters} \label{attribution-judge-prompts-and-parameters}

In both experiments, we used the same two judge configurations to evaluate the four attribution stages. The corpus-search judge received one atomic fact at a time. It had read-only tools to search the source documents for \texttt{source\_gap} or the LLM-wiki pages for \texttt{compilation\_loss}. We used the following system prompt:

\begin{Verbatim}[breaklines=true, breakanywhere=false, frame=single, framesep=6pt, label=\textbf{Corpus-search judge system prompt}, labelposition=topline]
You are a fact-verification judge for an evaluation of a knowledge base.

You are given ONE atomic fact and read-only search tools over a corpus of source documents (list_dir, read_file, files_matching, find_files). Determine whether the corpus supports the fact.

- Search until you are confident. Start with `files_matching` to find which files mention an entity or keyword from the fact, then `read_file` a candidate for surrounding context.
- A fact is SUPPORTED only if the corpus contains an explicit statement that directly implies it (paraphrases are fine); NOT SUPPORTED if you find no evidence after a reasonable search, or if the corpus contradicts it.
- Never invent evidence. Only cite text you actually retrieved.
\end{Verbatim}

It ran at temperature 0 with a limit of 128,000 output tokens per model call, and returns a structured verdict recording its reasoning, the evidence location, the evidence quote, and a supported boolean. We set no explicit cap on the number of search turns in this configuration. The retrieval loop was bounded only by the per-turn token budget and ended when the judge returned its verdict.

The corpus-search judge had lower limits on file reads and listings than the answering agent. Its \texttt{read\_file} tool returned at most the first 30,000 characters of a file, and each listing returned at most 200 entries. For both the answering agent and the corpus-search judge, \texttt{files\_matching} returned at most 2,000 paths per call. In Experiment A, the same 33,027-character raw document exceeded the read cap at all four sizes. At 150, 250, 400, and 600 documents, respectively, 0, 1, 2, and 3 Claude Sonnet 4.6 wiki pages exceeded it. No Qwen3-32B wiki page exceeded 30K characters. In Experiment B, 3 of 534 wiki pages and none of 239 raw documents exceeded it. In a post hoc check, we used AI agents to screen 184 compilation-loss verdicts against wiki text beyond the cap. They found no supporting passage for any of the eight flagged cases. Thus, we don't expect this cap to have influenced the results.

The single-passage judge, used for \texttt{retrieval\_miss} and \texttt{generation\_failure}, received one atomic fact and one passage of already-retrieved text, with no search step:

\begin{Verbatim}[breaklines=true, breakanywhere=false, frame=single, framesep=6pt, label=\textbf{Passage-judge system prompt}, labelposition=topline]
You are a fact-verification judge.

Given ONE atomic fact and a passage of text, determine whether the passage supports the fact. A fact is SUPPORTED only if the passage contains an explicit statement that directly implies it (paraphrases are fine, but the connection must be clear from the passage alone — do not rely on outside knowledge).
\end{Verbatim}

It ran at temperature 0 with a 32,000-token output cap (the same cap reported for Experiment B's grading run in Appendix~\ref{app:expb-grading}), and returned a structured verdict via a forced tool call recording its reasoning, then a supported boolean. The corpus-search judge and the passage judge each marked a reference fact as supported or not supported. Neither awarded partial credit. 

\begin{figure}
\centering
\pandocbounded{\includegraphics[keepaspectratio]{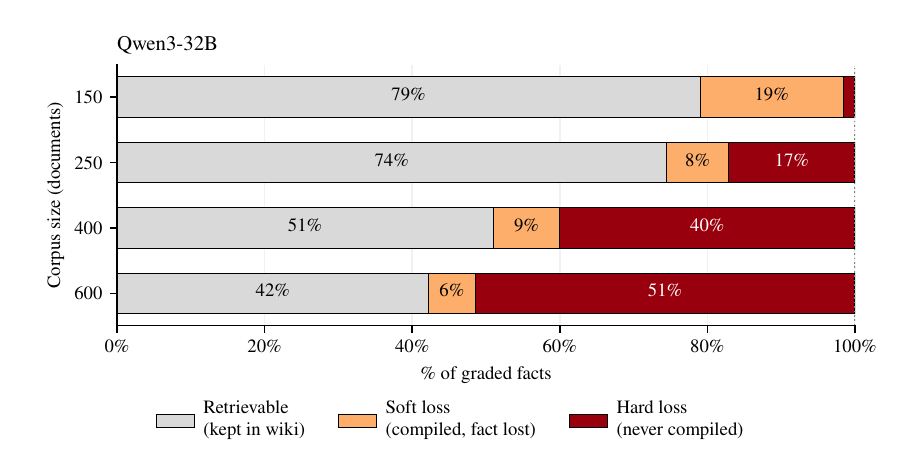}}
\caption{Hard versus soft compilation loss under Qwen3-32B, by corpus size. Each horizontal bar partitions the graded reference facts in the \texttt{wiki} treatment by compilation outcome. Percentages are of the Qwen3-32B reference facts that received a compilation verdict, which is all 510 at 150 and 400 documents and 509 at 250 and 600 documents. The 510 facts are the same set graded in every treatment (see Figure~\ref{fig:waterfall}). \texttt{Retrievable} facts are ones the judge found supported by the compiled LLM-wiki (light gray). \texttt{Soft\ loss} facts have a source document that compiled, yet the judge did not find them in the LLM-wiki (orange). \texttt{Hard\ loss} facts have a source document that never entered the LLM-wiki because its compilation step exceeded the model's usable-input ceiling (16,384 tokens in this setup) and was skipped (dark red). Hard loss grows from 2\% at 150 documents to 51\% at 600, while soft loss stays between 6\% and 19\% with no upward trend. Qwen's degradation at larger corpora therefore comes from document-admission failure; the judge found no decline in per-document compilation fidelity. Percent labels are rounded; a segment below 6\% is left unlabeled. This figure partitions facts differently from Figure~\ref{fig:waterfall}, so its percentages are not the compilation-loss percentages reported there. Here a fact is classified by whether the judge searching the LLM-wiki supported it and, if not, by whether its source document compiled. Figure~\ref{fig:waterfall} instead assigns each fact to the first stage that dropped it, so a fact the source-gap stage stopped never reaches the compilation stage there while it still counts as a soft loss here.}\label{fig:loss-split}
\end{figure}

\section{Experiment B Grading-Run Diagnostics} \label{app:expb-grading}

\begin{figure}
\centering
\pandocbounded{\includegraphics[keepaspectratio]{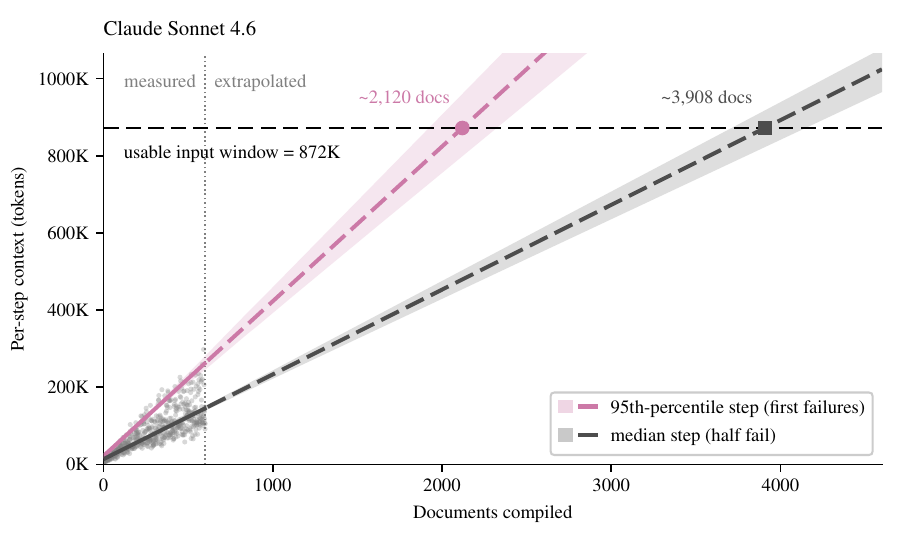}}
\caption{Extrapolated context wall for Claude Sonnet 4.6 on Experiment A's single-hop corpora. Each gray point is one compilation step from the 601-document run, plotted as that step's total input tokens against the number of documents compiled so far. The per-step input is the full LLM-wiki index re-read, plus the pages the agent opened, plus the current source document. It grows linearly with corpus size because the agent re-reads the whole index at every step. Two quantile regressions summarize the growth: the 95th-percentile step (reddish-purple), which tracks the most expensive steps, and the median step (gray). Solid segments cover the measured run; dashed segments extrapolate beyond it. The dashed horizontal line is the usable input window, 872K tokens, equal to the model's 1M context less the 128K output reservation these runs used. A compilation step is skipped once its input exceeds this window. The 95th-percentile step first crosses the window near 2,120 documents (95\% CI {[}1,923, 2,323{]}), where about one step in twenty would exceed the window; the median step crosses near 3,908 documents ({[}3,711, 4,148{]}), where about half of the steps would. The bands are 95\% bootstrap confidence intervals on each fitted quantile line (800 resamples); they show uncertainty in where the line sits, not the scatter of individual steps. The crossing is specific to this corpus: the slope is set by these documents' lengths and by the ratio of LLM-wiki text to source text in this compile, so a corpus of longer documents reaches the wall at fewer documents. This locates for Sonnet the same wall that stopped Qwen near 100 documents with its 16K input allocation (Figure~\ref{fig:loss-split}). A larger window moves the wall to a larger corpus; it does not remove it.}\label{fig:context-wall}
\end{figure}

We graded all three treatments (raw, stapled, LLM-wiki) over the 62 multi-hop questions with a single frozen judge configuration (Claude Sonnet 4.6, output-token cap 32,000). The LLM-wiki treatment ran the full four-stage attribution. Raw and stapled ran the three stages that omit \texttt{compilation\_loss}.

Transient judge-call failures (Bedrock read-timeouts and service-unavailable errors) were recovered by re-running the resumable pipeline. Two \texttt{source\_gap} verdicts did not recover, one in raw and one in LLM-wiki.

Both residual failures repeated on every retry. In each, the judge searched and re-read near-miss passages until it exhausted its output-token budget without committing to a verdict. 

\subsection{Effect on Each Analysis} \label{effect-on-each-analysis}

In Experiment B, the corpus-search judge returned no verdict for two reference facts among the 62 multi-hop questions: one in the raw treatment and one in the LLM-wiki treatment. We counted both as source gaps because our attribution rule required the judge to confirm support in the source documents. In these two cases, the source-gap label recorded a failed judge call. The missing verdicts affected the attribution counts but not per-question claim recall or per-query cost. The three analyses treat these two facts differently:

\begin{itemize}
\tightlist
\item
  \textbf{Per-question claim recall} was the fraction of reference facts supported by the generated answer. For both affected facts, the judge recorded whether the answer supported the fact, so the missing source judgments did not affect either question's recall score.
\item
  \textbf{Per-query cost} comes from the retrieval phase, not the grading judge, so it is untouched by these failures.
\item
  \textbf{The attribution breakdown} is the one place the two failures are pooled with genuine verdicts. They are 2 of the 1,049 facts attributed to \texttt{source\_gap} (0.2\%), so including or excluding them moves any stage's percentage by less than 0.1 percentage points.
\end{itemize}

\subsection{Decomposition Failures and Re-Decomposition} \label{decomposition-failures-and-re-decomposition}

In Experiment B, we decomposed each reference answer separately for the raw, stapled, and LLM-wiki treatments. For nine of the 62 questions, at least one decomposition produced unusable output: a single string instead of a fact list, or a list whose entries described the tool call rather than stating facts from the reference answer. For eight of those questions, all three decompositions failed. For the ninth, only the stapled treatment produced a usable list.

We regenerated the unusable lists and re-graded their facts. Grades for unaffected questions did not change. The Experiment B claim-recall analysis used the corrected grading for all 62 questions. When we repeated the analysis excluding the nine affected questions, we again found no statistically significant difference in claim recall among the three treatments (Friedman $\chi^2_2 = 0.49$, $p = 0.78$, Kendall's $W = 0.005$, $n = 53$).

\FloatBarrier

\section{Compilation System Prompt} \label{app:compile-prompt}

Every graded compilation run used the system prompt below, unchanged across all  LLM-wiki compilers. The document-specific fields (id, source type, title, and content) were supplied in the first user message of each step, not in the system prompt. The run logs confirmed the workflow was followed: \texttt{read\_index} was the first tool call on every compilation step at every corpus size.

\begin{Verbatim}[breaklines=true, breakanywhere=false, frame=single, framesep=6pt, label=\textbf{Compilation system prompt}, labelposition=topline]
You are a knowledge compiler. Your job is to integrate a source document into a LLM-wiki.

## Rules
1. Preserve ALL facts from the source document. Do not summarize away details.
2. Organize information by topic, not by source. Merge related facts into existing pages.
3. When facts contradict existing LLM-wiki content, keep both and note the contradiction.
4. Every claim in the LLM-wiki must be traceable to a source. Add inline citations: [source: {doc_id}].
5. Use clear markdown structure: headings, bullet points, tables where appropriate.
6. Do not invent information. Only write what the source document states.

## Workflow
1. Read the source document (provided in the user message).
2. Call read_index() to see what pages exist.
3. Call search_wiki() with key terms from the source to find relevant pages.
4. Call read_page() for any relevant results.
5. Decide: update existing pages or create new ones.
6. Call write_page() or update_page() for each change. For every write_page/update_page call, provide a concise one-line `summary` (<= 15 words) describing the page's content for the LLM-wiki index.
7. When done, stop (do not call any more tools).

## Output format for LLM-wiki pages
- Each LLM-wiki page is standalone markdown.
- First line: `# Page Title`
- Use `## Sections` to organize content within a page.
- Keep pages focused on a single topic. Split broad topics into multiple pages.
\end{Verbatim}

\section{Fact-Decomposition System Prompt} \label{app:decomp-prompt}

Atomic-fact decomposition used the system prompt below, with the reference answer supplied as the user message. The model was forced to call a single tool, \texttt{record\_facts}, whose input schema is an object with one property, \texttt{facts}, an array of strings. The decomposition was the array returned by that forced call. The call ran at temperature 0 with a 32{,}000-token output cap. We extracted facts only when the model requested \texttt{record\_facts} and supplied a list of strings. If generation stopped for another reason, such as reaching the output-token limit, we rejected the response rather than using a potentially incomplete list. 

The prompt's illustrative examples named internal Amazon systems, shown here as \texttt{[REDACTED]} for public release. These names appear only as examples of how to phrase and split a fact. The evaluation data is the third-party EnterpriseRAG-Bench benchmark \citep{sun2026enterpriseragbench} and has no connection to those systems. The redaction affects presentation only, not the decomposition applied to the reported data.

\begin{Verbatim}[breaklines=true, breakanywhere=false, frame=single, framesep=6pt, label=\textbf{Fact-decomposition system prompt}, labelposition=topline]
You decompose an answer into atomic facts for evaluation.

An atomic fact is a single, verifiable claim about a specific entity, relationship, attribute, or event. It stands on its own — a reader who has never seen the original question or answer can still evaluate whether the claim is true.

- Each fact is a single declarative sentence.
- Each fact is fully self-contained: never use a pronoun ("it", "this", "the system") without naming the referent. Rewrite "It runs monthly" as "[REDACTED] runs monthly."
- Preserve specificity: numbers, names, dates, acronyms, technical terms exactly as they appear.
- No hedge words ("might", "usually", "approximately") unless the source itself hedges.
- Split compound claims: "[REDACTED] produces [REDACTED] and [REDACTED]" becomes two facts.
- Emit only objectively checkable claims. Skip opinions, recommendations, and subjective statements ("the dashboard is easy to use"), which have no ground truth to verify against.
\end{Verbatim}

\clearpage

\section{Agentic-Retrieval System Prompt} \label{app:retrieval-prompt}

In Experiments A and B, the answering agent received the same system prompt for every question. We supplied the question separately as the first user message.

  \begin{Verbatim}[breaklines=true, breakanywhere=false, frame=single, framesep=6pt, label=\textbf{Agentic-retrieval system prompt}, labelposition=topline]
You are answering a question using ONLY a corpus of documents you search with read-only tools (list_dir, read_file, files_matching, find_files).

- The answer may require assembling facts from MORE THAN ONE document. Keep searching until you have gathered every part of the answer, then stop.
- Start with `files_matching` to list which files mention an entity or keyword, then `read_file` the promising candidates for their full context.
- Base the answer solely on what you retrieved. If the corpus does not contain the answer, say so explicitly rather than guessing.
  \end{Verbatim}

\section{Experiment B Question Categories} \label{app:expb-categories-sec}

The 62 multi-hop questions are drawn from four EnterpriseRAG-Bench \citep{sun2026enterpriseragbench} categories, identical across the three treatments. Table~\ref{tab:expb-categories} gives the per-category counts. The category descriptions are quoted from \citet{sun2026enterpriseragbench}.

\begin{table}[b]
\centering
\begin{tabular}{lrp{0.55\linewidth}}
\hline
Category & Questions & Description \\
\hline
Project related & 39 & Aggregating knowledge from related documents within a single project. \\
Completeness & 11 & Requires fetching all relevant documents exhaustively. \\
Constrained & 11 & Qualifiers narrow multiple relevant documents to one correct answer. \\
Conflicting info & 1 & Documents contradict each other; requires a complete, correct answer. \\
\hline
Total & 62 & \\
\hline
\end{tabular}
\caption{EnterpriseRAG-Bench categories of the 62 multi-hop questions, with counts and the category descriptions of \citet{sun2026enterpriseragbench}.}
\label{tab:expb-categories}

\end{table}

\FloatBarrier
\section{Supplemental Results} \label{app:supplemental-results}
This appendix reports the paired difference in claim recall, LLM-wiki minus raw, with its Wilcoxon and Holm-corrected \emph{p} values at each corpus size.

\begingroup
\setlength{\tabcolsep}{4.95pt}
  \begin{table}[htbp]
  \centering
  {\small
  \setlength{\tabcolsep}{3pt}
  \begin{tabular}{@{}rrcrrrcrr@{}}
  \toprule
  & \multicolumn{4}{c}{Qwen3-32B}
  & \multicolumn{4}{c}{Claude Sonnet 4.6} \\
  \cmidrule(lr){2-5}\cmidrule(lr){6-9}
  Corpus size & $\Delta$ & 95\% CI & $p$ & Holm $p$
              & $\Delta$ & 95\% CI & $p$ & Holm $p$ \\
  \midrule
  150 & \textbf{+0.188} & $[+0.097,+0.282]$ & 0.0004 & \textbf{0.002}
      & $-0.030$ & $[-0.076,-0.007]$ & 0.059 & 0.118 \\
  250 & $+0.087$ & $[-0.008,+0.182]$ & 0.095 & 0.286
      & $-0.001$ & $[-0.021,+0.030]$ & 0.61 & 0.610 \\
  400 & $-0.002$ & $[-0.075,+0.065]$ & 0.88 & 0.882
      & $-0.020$ & $[-0.048,-0.006]$ & 0.025 & 0.076 \\
  600 & $+0.039$ & $[-0.047,+0.125]$ & 0.31 & 0.622
      & $-0.030$ & $[-0.067,-0.014]$ & 0.004 & \textbf{0.018} \\
  \bottomrule
  \end{tabular}\par}
  \caption{Paired difference in per-question claim recall, compiled LLM-wiki
  minus raw sources, over the 100 evaluation questions at each corpus size.
  A positive value favors the LLM-wiki. A question a treatment did not answer
  is scored at recall 0 and kept in the pair rather than dropped, which applies
  to the Qwen raw treatment's context-overflow failures
  (Appendix~\ref{app:overflow-sensitivity}). Intervals are BCa bootstrap over
  questions (10,000 resamples); \emph{p} values are two-sided Wilcoxon signed-rank
  on the same pairs. The Holm column corrects across the four corpus sizes within
  each model. Bold marks the two comparisons that remain significant after
  correction. }
  \label{tab:paired-diff}
  \end{table}

\endgroup

\subsection{Closed-Book Control} \label{app:closed-book}

Rescued facts (Section~\ref{method-sequential-failure-attribution}) could come from the answering model's own parametric knowledge from training. This section measures how many reference facts parametric knowledge could explain, using two passage judges.

The first pass judged every reference fact against its question text, under the ``Presupposition judge system prompt'' below. It asked whether the question presupposes the fact, so that a reader could state the fact from the question's wording alone. The passage-judge prompt of Appendix~\ref{attribution-judge-prompts-and-parameters} is unsuitable here because it reads a question as asserting nothing. Of 510 Qwen3-32B-set facts, 34 (6.7\%) were presupposed by their question; of 501 Claude Sonnet 4.6-set facts, 36 (7.2\%). For example, qst\_0038 asks ``In the sandbox onboarding demo with NimbusApps, what median and p95 latency did the 50-concurrency 1-minute performance run report?'' Its reference answer is ``The 1-minute, 50-concurrency performance run reported a median latency of 230ms and a p95 latency of 420ms,'' which decomposed into four facts: the run lasted one minute, it used a concurrency of 50, the median latency was 230ms, and the p95 latency was 420ms. The judge marked the first two as presupposed and the last two, the values the question asks for, as not. These facts were credited to any answer that restates the question, in every treatment, whether or not the agent found the source.

\begin{Verbatim}[breaklines=true, breakanywhere=false, frame=single, framesep=6pt, label=\textbf{Presupposition judge system prompt}, labelposition=topline]
You are a fact-verification judge.

Given ONE atomic fact and a QUESTION, determine whether the question presupposes the fact: whether the question, as asked, already takes the fact for granted, so that a reader who knew nothing else could state the fact from the question's wording alone. Only the question's own wording counts. Do not use outside knowledge, and do not infer what the answer to the question might be. A fact that the question ASKS FOR is not presupposed.
\end{Verbatim}

The second pass was the closed-book test. Each model answered the 100 questions with no corpus and no tools, one call per question at temperature 0, under the ``Closed-book system prompt'' below, and the answers were graded against the same fact sets with the passage judge used for the \texttt{generation failure} stage. Qwen3-32B was credited with 54 of 510 facts and Claude Sonnet 4.6 with 19 of 501. Of those, 22 and 11 are presupposed facts the answer restated. Excluding presupposed facts leaves the credits that could reflect knowledge: \textbf{32 of 476 (6.7\%)} for Qwen3-32B and \textbf{8 of 465 (1.7\%)} for Sonnet (Table~\ref{tab:closed-book}). These count what each model volunteered. Sonnet declined 80 of the 100 questions and Qwen3-32B declined 9, which accounts for most of the gap between the two figures. For example, qst\_0024 asks for ``the default time limit for automatically expiring guest or contractor accounts'' in a plan; the reference answer gives 30 days. Qwen3-32B answered ``typically 30 days if no custom expiration policy is configured,'' a common default that happened to match. The reference answer's other two facts, that the plan sets an expiry policy and that extensions need manager approval, were not credited. 

\begin{Verbatim}[breaklines=true, breakanywhere=false, frame=single, framesep=6pt, label=\textbf{Closed-book system prompt}, labelposition=topline]
You are answering a question from your own knowledge. You have no documents, no search tools, and no corpus.

- Answer directly, from what you know.
- Give your best attempt even if you are not certain.
\end{Verbatim}

\begin{table}[tbp]
\centering\small
\setlength{\tabcolsep}{4pt}
\begin{tabular}{@{}lrrrrrr@{}}
\toprule
 & & \multicolumn{3}{c}{Credited} & \multicolumn{2}{c}{Questions} \\
\cmidrule(lr){3-5}\cmidrule(l){6-7}
Model & Presupposed & Presupposed & Not & Not (\%) & Answered & Declined \\
\midrule
Qwen3-32B & 34 / 510 & 22 & 32 & 32 / 476 (6.7\%) & 91 & 9 \\
Claude Sonnet 4.6 & 36 / 501 & 11 & 8 & 8 / 465 (1.7\%) & 20 & 80 \\
\bottomrule
\end{tabular}
\caption{Closed-book control. Presupposed: reference facts the presupposition judge found stated in the question. Credited: facts the passage judge credited to the closed-book answer, split by whether the fact is presupposed. Not presupposed, as a percentage of the non-presupposed facts, counts what the model volunteered from its own knowledge; a declined question earns no credit. Answered: the model committed to a specific value, with or without a disclaimer; declined is the remainder.}
\label{tab:closed-book}

\end{table}

\clearpage

\section{Context-Overflow Sensitivity Check} \label{app:overflow-sensitivity}

We reserved half of Qwen3-32B's 32{,}768-token context window for output, leaving 16{,}384 tokens for input on each model call. The input included the system prompt, the question, and any messages and tool results accumulated during retrieval. When the input exceeded that limit, the request failed and the model returned no answer. With raw documents, this happened on 9 of 100 questions at 150 documents, 9 at 250, 1 at 400, and 4 at 600. We observed no such failures for Qwen3-32B with the LLM-wiki or for Claude Sonnet 4.6 with either treatment.

In the main text analysis, we kept each unanswered question in the comparison and assigned it zero recall for raw retrieval. Because only raw-document requests failed, we checked whether this scoring rule affected the LLM-wiki advantage at 150 documents.

\subsection{Estimating Recall for the Nine Unanswered Questions}

In Experiment A, we asked the same 100 questions at each corpus size. For the nine questions Qwen3-32B did not answer with 150 raw documents, we replaced each zero score with the model's mean recall on that question in the 250-, 400-, and 600-document runs that returned an answer. For eight questions, recall was zero in every completed run. For the ninth, recall was 1.0 at 250 documents and zero at 400 and 600, so its replacement score was $1/3$.

With these replacements, the LLM-wiki advantage at 150 documents fell from 18.8 to 18.5 percentage points and remained statistically significant after Holm correction (Table~\ref{tab:overflow-sensitivity}).

 \subsection{Sensitivity to Unanswered Questions}

In this post hoc check, we compared three ways to handle failed raw-document requests: score them as zero, drop the question from both treatments, or estimate its raw score from completed runs at other corpus sizes (Table~\ref{tab:overflow-sensitivity}). Under all three scoring rules, 150 documents was the only corpus size at which Qwen3-32B showed a statistically significant difference between treatments after Holm correction.

If larger corpora made retrieval harder, scores from those runs could underestimate raw recall at 150 documents. Dropping the nine unanswered questions avoided that assumption: on the remaining 91 questions, mean claim recall was 17.4 percentage points higher with the LLM-wiki.
  
\begin{table}[htbp]
\centering
\begin{tabular}{@{}lrcrr@{}}
\toprule
Handling of failed requests & Pairs & Difference [95\% CI] & Holm (4) & Holm (8) \\
\midrule
Score as zero             & 100 & $18.8\ [9.7, 28.2]$ & 0.002 & 0.003 \\
Drop the pair             &  91 & $17.4\ [8.1, 27.0]$ & 0.007 & 0.014 \\
Estimate from other sizes & 100 & $18.5\ [9.3, 27.9]$ & 0.002 & 0.004 \\
\bottomrule
\end{tabular}
\caption{All three ways of handling unanswered raw-document questions led to the
  same conclusion. At 150 documents, Qwen3-32B's mean claim recall was
  17.4--18.8 percentage points higher with the LLM-wiki than with raw
  documents, and the difference remained statistically significant under
  both Holm corrections. At the three larger corpus sizes, no scoring rule
  yielded a statistically significant difference. The 95\% BCa intervals used 10{,}000
resamples of paired questions. For each rule, we adjusted the two-sided
Wilcoxon signed-rank $p$ values across the four Qwen corpus sizes (Holm 4)
or all eight model-by-size comparisons (Holm 8).}
\label{tab:overflow-sensitivity}
\end{table}

\clearpage

\section{Retrieval Behavior: Documents Opened per Question} \label{app:docs-read}

\begin{figure}[hb]
\centering
\pandocbounded{\includegraphics[keepaspectratio]{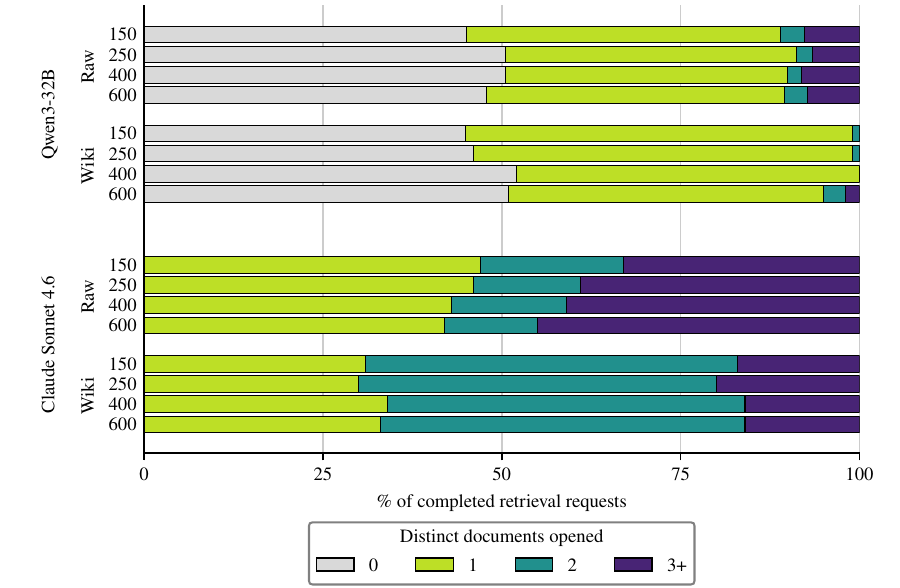}}
\caption{Distinct documents opened per completed retrieval request. Each bar represents one model, treatment, and corpus size and partitions completed requests by whether the agent opened 0, 1, 2, or at least 3 distinct documents. Qwen3-32B raw requests that exceeded the context limit have no retrieval record and are excluded; its bar denominators are 91, 91, 99, and 96 at 150, 250, 400, and 600 documents. All other bars have $n=100$. Qwen3-32B opened no document on about half of its completed requests under both treatments. Claude Sonnet 4.6 opened at least one on every request; under raw retrieval, its three-or-more-document proportion rose from 33\% to 45\%.}\label{fig:docs-read}
\end{figure}

At 150 documents, Qwen3-32B opened at least one file on about 55\% of completed requests in both treatments (Figure~\ref{fig:docs-read}). Among requests where it opened a file, claim recall was higher with the LLM-wiki than with raw documents (Table~\ref{tab:qwen-search-extraction}).

\begin{table}[b]
\centering
\begin{tabular}{llrr}
\toprule
Treatment & Corpus size & Questions read & Recall given a read \\
\midrule
Raw  & 150 & 50 & 0.40 \\
Raw  & 250 & 45 & 0.49 \\
Raw  & 400 & 49 & 0.45 \\
Raw  & 600 & 50 & 0.37 \\
\addlinespace
Wiki & 150 & 55 & 0.80 \\
Wiki & 250 & 54 & 0.55 \\
Wiki & 400 & 48 & 0.51 \\
Wiki & 600 & 49 & 0.48 \\
\bottomrule
\end{tabular}
\caption{Qwen3-32B recall once a document is opened, by treatment and corpus size.
``Recall given a read'' is the fraction of relevant facts recalled among the questions
on which the answerer read at least one document; the questions counted are those in
Figure~\ref{fig:docs-read}'s non-zero segments. Raw has fewer than 100 questions at
some sizes because of the context-overflow failures described in
Appendix~\ref{app:overflow-sensitivity}. This table conditions only on opening at
least one document; it therefore combines whether the agent selected an answer-bearing
file with how much the answer recovered from that file.}
\label{tab:qwen-search-extraction}

\end{table}

\clearpage

\section{\texorpdfstring{Lexical Alignment Between Reference and Generated Answers}{Lexical Alignment Between Reference and Generated Answers}} \label{app:lexical-alignment}

The benchmark reference answers were based on the raw documents. In a post hoc analysis of Experiment~A, we asked whether Claude Sonnet 4.6 used more of the reference wording when answering from raw documents than when answering from the LLM-wiki. We compared answers to questions for which both treatments received full credit.

For each question we compared the benchmark reference answer with each treatment's generated answer using \textbf{ROUGE-2 recall} \citep{lin2004rouge}: the fraction of the reference answer's adjacent word pairs that also appear in the generated answer, counted as a multiset so a repeated pair must be matched as often as it occurs. We computed it with the \texttt{rouge\_score} package. Two variant choices are needed to interpret the values. First, we report \emph{recall} of the reference rather than the F-measure: generated-answer length is uncontrolled, and an F-measure would penalize a correct answer that reproduces the reference and then adds detail. Second, we disable stemming, because the quantity of interest is verbatim reuse and a stemmer would credit morphological variants that are not verbatim. The figures reported here are unstemmed ROUGE-2 recall of the reference answer.

Even when both answers earned credit for every reference fact, Claude Sonnet 4.6 matched the reference wording more closely on average when it used raw documents than when it used the LLM-wiki. Mean ROUGE-2 recall was higher for raw answers at all four corpus sizes (Table~\ref{tab:lexical-alignment}). The paired difference was significant at three sizes before correction and at 400 and 600 documents after Holm correction across the four sizes. Mean answer lengths differed by less than 6\% at every size, with LLM-wiki answers slightly longer in each case.

\begin{table}[hb]
\centering
\small
\begin{tabular}{rrrrrrrrr}
\toprule
& & \multicolumn{3}{c}{ROUGE-2 recall (no stemming)} & &
\multicolumn{3}{c}{Answer length (tokens)} \\
\cmidrule(lr){3-5} \cmidrule(lr){7-9}
Corpus size & Questions & Raw & Wiki & $\Delta$ & $p$ & Raw & Wiki & $\Delta$ length \\
\midrule
150 & 82 & 0.529 & 0.502 & $+0.027$ & 0.026 & 197 & 200 & $+1.7\%$ \\
250 & 83 & 0.528 & 0.510 & $+0.019$ & 0.149 & 193 & 205 & $+5.7\%$ \\
400 & 81 & 0.538 & 0.500 & $+0.038$ & 0.002 & 194 & 201 & $+3.7\%$ \\
600 & 81 & 0.544 & 0.498 & $+0.046$ & 0.0002 & 209 & 209 & $+0.1\%$ \\
\bottomrule
\end{tabular}
\caption{At all four corpus sizes in Experiment~A, Claude Sonnet 4.6's
  answers shared more wording with the reference answers on average when it
  used raw documents than when it used the LLM-wiki. This post hoc comparison
  included only questions for which both answers earned credit for every
  reference fact. $\Delta$ is the difference in mean unstemmed ROUGE-2 recall
  (raw minus LLM-wiki). The table reports unadjusted $p$ values from paired
  Wilcoxon signed-rank tests across questions. Length is the mean answer
  length in tokens. $\Delta$ length is the percentage change in mean
  length from raw documents to the LLM-wiki.}
\label{tab:lexical-alignment}

\end{table}

\section{LLM-Wiki Corpus Expansion} \label{app:corpus-expansion}

The Experiment B LLM-wiki is larger than the raw corpus it was compiled from. It has 534 pages against 239 source documents, and 1{,}109{,}367 tokens against 502{,}274, a ratio of about 2.2 (Table~\ref{tab:expb-corpus-stats}).

\begin{table}[htbp]
\centering
\begin{tabular}{@{}lrrrrr@{}}
  \toprule
  & & & \multicolumn{3}{c}{Tokens per file} \\
  \cmidrule(lr){4-6}
  Treatment & Total files & Total tokens & Mean & Median & Max \\
  \midrule
  raw     & 239 &   502,274 & 2,102 & 1,983 &  5,436 \\
  stapled &  62 &   546,947 & 8,822 & 6,460 & 28,924 \\
  wiki    & 534 & 1,109,367 & 2,077 & 1,735 & 11,837 \\
  \bottomrule
\end{tabular}
\caption{Descriptive statistics for Experiment B treatments. The LLM-wiki
  corpus has the largest number of files and largest number of tokens of all
  treatments. Token counts computed as total characters divided by four.
  The stapled corpus exceeds raw in total size because a document cited by
  more than one question is duplicated into each of those questions' files.}
\label{tab:expb-corpus-stats}
\end{table}

\subsection{Where the Extra Tokens Are} We classified each line of every wiki page by markdown role. About 43\% of the wiki's tokens are structure that exists in no raw document. The largest parts are inline \texttt{[source: dsid\_\ldots]} citations that record each fact's provenance (about 16\% of tokens) and per-page \emph{Series} and \emph{See also} navigation blocks, which consist mostly of cross-reference links to related pages (about 16\%). Section headings account for about 6\%, link targets in body text for about 3\%, and YAML frontmatter with index summaries for about 2\%. Removing this scaffolding and comparing only body prose brings the wiki-to-source token ratio down from 2.2 to about 1.25, so the compiled prose itself is only modestly larger than the sources, consistent with light added connective and summary text. These percentages come from a line-level classification and are approximate. 

\subsection{How the Compiler Organized Wiki Pages} 
The compiler often gave different parts of a topic their own pages. For example, the Edge Shadow Telemetry overview links to one page on what data to collect and another on sampling and privacy. Judging by shared filename prefixes, about three quarters of the wiki pages appear to belong to groups covering the same topic. About a third of pages cite two or more distinct source documents (mean 1.7 source documents per page, maximum 10), and every one of the 239 source documents is cited somewhere in the wiki. The ratio of page-update calls to new-page calls during compilation was about 0.7, so the compiler frequently revised an existing page rather than only appending new ones.

\section{EnterpriseRAG-Bench License Notice} \label{app:benchmark-license}

This paper quotes text from the EnterpriseRAG-Bench dataset \citep{sun2026enterpriseragbench}. The dataset is distributed under the MIT License, which we reproduce here: 

{
\smallskip
\noindent MIT License. Copyright (c) 2026 DanswerAI, Inc.

\smallskip
\noindent Permission is hereby granted, free of charge, to any person obtaining a copy of this software and associated documentation files (the ``Software''), to deal in the Software without restriction, including without limitation the rights to use, copy, modify, merge, publish, distribute, sublicense, and/or sell copies of the Software, and to permit persons to whom the Software is furnished to do so, subject to the following conditions:

\smallskip
\noindent The above copyright notice and this permission notice shall be included in all copies or substantial portions of the Software.

\smallskip
\noindent THE SOFTWARE IS PROVIDED ``AS IS'', WITHOUT WARRANTY OF ANY KIND, EXPRESS OR IMPLIED, INCLUDING BUT NOT LIMITED TO THE WARRANTIES OF MERCHANTABILITY, FITNESS FOR A PARTICULAR PURPOSE AND NONINFRINGEMENT. IN NO EVENT SHALL THE AUTHORS OR COPYRIGHT HOLDERS BE LIABLE FOR ANY CLAIM, DAMAGES OR OTHER LIABILITY, WHETHER IN AN ACTION OF CONTRACT, TORT OR OTHERWISE, ARISING FROM, OUT OF OR IN CONNECTION WITH THE SOFTWARE OR THE USE OR OTHER DEALINGS IN THE SOFTWARE.\par}

\clearpage
\bibliography{references}

\end{document}